\documentclass[floatfix, reprint, superscriptaddress, amsmath,amssymb,aps, prx,unsorted, nobibnotes, citeautoscript]{revtex4-2}
\usepackage{amsmath,amssymb,amsfonts}
\usepackage{amsthm}
\usepackage{physics}
\usepackage{graphicx}
\usepackage{dcolumn}
\usepackage{bm}
\usepackage{lipsum}
\usepackage{xcolor}
\usepackage{booktabs, makecell}
\usepackage{placeins}
\usepackage{parskip}
\usepackage{docmute}

\usepackage{comment}
\usepackage{hyperref}

\providecommand{\dg}{^{\dagger}}
\providecommand{\Uop}{\mathcal{U}}
\providecommand{\Gam}[1]{\Gamma[#1]}

\providecommand{\nocc}{n_{\mathrm{occ}}}
\providecommand{\nvir}{n_{\mathrm{vir}}}
\theoremstyle{plain}

\theoremstyle{remark}

\makeatletter
\let\SI@hangfrom@section\@hangfrom@section
\let\SI@sectioncntformat\@sectioncntformat
\makeatother

\begin{document}

\title{Sample-Based Quantum Diagonalization of Similarity-Transformed Hamiltonians for Strongly Correlated Systems}
\author{Emanuele Ricci}
\affiliation{Center for Scalable Data Analytics and Artificial Intelligence (ScaDS.AI) Dresden/Leipzig, 01069 Dresden, Germany}
\affiliation{Technical University Dresden, 01069 Dresden, Germany}
\author{Werner Dobrautz}
\affiliation{Center for Scalable Data Analytics and Artificial Intelligence (ScaDS.AI) Dresden/Leipzig, 01069 Dresden, Germany}
\affiliation{Technical University Dresden, 01069 Dresden, Germany}
\affiliation{Center for Advanced Systems Understanding (CASUS), 02826 G\"orlitz, Germany}
\affiliation{Helmholtz-Zentrum Dresden-Rossendorf (HZDR), 01328 Dresden, Germany}

\begin{abstract}
Sample-based quantum diagonalization (SQD) uses a quantum processor to sample determinants from a correlated circuit and diagonalizes the Hamiltonian classically in the subspace they span. However, for strongly correlated systems both steps are limited. The circuits commonly used in SQD, unitary cluster Jastrow circuits with parameters taken from coupled-cluster amplitudes, return mostly the Hartree--Fock determinant, and the subspace needed for a given accuracy grows rapidly with the system size. We address both limitations with the transcorrelated (TC) similarity transformation of the Hubbard Hamiltonian, which leaves the spectrum unchanged and which we use at two values of its Jastrow parameter. A positive value spreads the state from which the circuit parameters are taken over more determinants, which enlarges the sampled space in a controlled way, while a negative value gives a compact Hamiltonian for the diagonalization. Since this Hamiltonian is not Hermitian, we extend SQD to non-Hermitian Hamiltonians, with a non-Hermitian solver in the sampled subspace and a configuration recovery based on the right eigenvector, so that SQD can also be applied to other non-Hermitian problems. On the same sampled determinants, the compact Hamiltonian gives a lower error in all our simulations and hardware runs, typically by an order of magnitude. The spread state needs about an order of magnitude fewer shots when sampled exactly and lowers the error by a similar factor with noiseless circuits at \(U/t=1\). On IBM quantum processors with up to 44 qubits, TC-SQD lowers the error of standard SQD by one to three orders of magnitude for Hubbard rings with up to 22 sites and two-dimensional clusters with up to 18 sites. Both gains come without additional quantum resources, since the transformation changes only the parameters of the circuit and the Hamiltonian that is diagonalized classically.
\end{abstract}

\maketitle

\section{Introduction}
\label{sec:intro}

The accurate determination of ground-state properties of interacting fermionic systems remains a central challenge in many-body physics. Even for minimal lattice models, the exponential growth of the Hilbert-space dimension rapidly makes exact diagonalization impractical. Among such models, the Hubbard Hamiltonian plays a prominent role\cite{hubbard1963}, as it captures the competition between kinetic delocalization and local Coulomb repulsion and therefore provides a standard benchmark for methods for strongly correlated systems\cite{leblanc2015hubbard,qin2022hubbard}.

Current noisy intermediate-scale quantum devices\cite{preskill2018nisq} are not yet able to solve generic many-body problems directly through deep coherent circuits or accurate large-scale energy estimation, but they are already well suited to one particularly valuable task: sampling from correlated quantum states. Quantum-selected configuration interaction (QSCI)\cite{kanno2023qsci} and its extension with configuration recovery, sample-based quantum diagonalization (SQD)\cite{robledomoreno2024sqd}, exploit this capability by using a quantum device to generate relevant determinants, while the final eigenvalue problem is solved classically in the subspace spanned by the sampled configurations. Variants sample from adaptively grown circuits\cite{nakagawa2024adaptqsci}, time-evolved states\cite{mikkelsen2025qsciTimeEvolved,sugisaki2025hsbqsci} or Krylov states\cite{yu2025skqd,piccinelli2025sqdrift}, or treat excited states\cite{barison2025extsqd} (see Ref.~\cite{motta2024subspace} for a review). These methods have been applied to molecules\cite{kaliakin2025intermolecular,akbar2026spinaware}, including large calculations that combine quantum processors with supercomputers\cite{robledomoreno2024sqd,shirakawa2027closedloop,merz2026crossing}, to Hubbard and other lattice models, also on Rydberg-atom processors and within embedding schemes\cite{Nogaki2026,nogaki2026ferromagnetism,leicester2026basis,bruenning2026skqdhubbard,yeteraydeniz2026rydberg,sriluckshmy2026ghostgutzwiller} and to periodic solids\cite{ohgoe2025qsciband,duriez2026bandgaps}. Their accuracy depends on whether the sampled subspace contains the determinants with significant ground-state weight, and for the Hubbard model the number of determinants needed for a fixed accuracy grows exponentially with the lattice size, even when they are taken in the order of their exact ground-state weight\cite{gaberle2026sqdhubbard}.

The circuit commonly used in SQD is the local unitary cluster Jastrow (LUCJ) ansatz\cite{motta2023lucj} with parameters taken from coupled-cluster amplitudes\cite{robledomoreno2024sqd}. Its sampled distribution is strongly concentrated on the Hartree--Fock determinant, so that most shots return the Hartree--Fock determinant or a few nearby configurations and new determinants are found slowly\cite{reinholdt2025qscilimits,vaquerosabater2026qsci,fujimoto2026hf,chongder2026pite}. The sampled space is therefore enlarged by additional steps, such as the product of all sampled $\alpha$ and $\beta$ strings\cite{robledomoreno2024sqd}, added single and double excitations of the sampled determinants\cite{barison2025extsqd}, an additional final orbital rotation of the circuit\cite{robledomoreno2023orbitalrotations,robledomoreno2024sqd}, circuit parameters optimized for the sampling\cite{lin2026lucjinit}, sampling in rotated or several orbital bases\cite{okuno2026rotatedframe,vanrossum2026sampling} or, as proposed for early fault-tolerant devices, amplitude amplification that suppresses determinants already found\cite{stockinger2026sqdaa}. These steps enlarge the sampled space heuristically, often without a physical justification for the determinants they add, and their individual contributions are difficult to separate\cite{brabec2026fixedbudget}. We instead improve the sampled space in a controlled way, with a correlated ansatz derived from an exact reformulation of the problem, the transcorrelated (TC) method\cite{hirschfelder1963poles,boys1969transcorrelated,tenno2000feasible}. Transcorrelation has been combined with full configuration interaction quantum Monte Carlo (FCIQMC)\cite{booth2009fciqmc,guther2020neci,luo2018tcfciqmc,cohen2019tc,dobrautz2019hubbardtc,jeszenszki2020ultracold,guther2021be2,dobrautz2022onepar,haupt2023jastrow}, coupled cluster\cite{liao2021tcPeriodicCC,schraivogel2021tcccsd,schraivogel2023tccc2,christlmaier2023xtc}, the density matrix renormalization group\cite{baiardi2020tcdmrg,corbett2025tcdmrg} and selected configuration interaction\cite{ammar2022tcsci,ammar2023tcSCI,ammar2024compactificationTC}, and has been applied to the Hubbard model\cite{tsuneyuki2008solids,wahlenstrothman2015,wahlenstrothman2016,dobrautz2019hubbardtc,sokolov2023exacttc,baiardi2020tcdmrg,corbett2025tcdmrg}. For this model, the similarity transformation with a Gutzwiller correlator\cite{gutzwiller1963,gutzwiller1965} gives a non-Hermitian Hamiltonian that is isospectral to the original one and contains an induced three-body term\cite{boys1969transcorrelated,dobrautz2019hubbardtc}, and it reshapes the determinant-space representation of the ground state. This makes transcorrelation a natural tool for controlling how correlation is distributed across the determinant basis: depending on the Jastrow parameter, the ground state is spread over more determinants or concentrated on fewer.

We use this control in both stages of SQD, with opposite signs of the Jastrow parameter (Fig.~\ref{fig:workflow}). In the sampling stage, a positive parameter $J_{\mathrm{samp}}$ moves weight away from the Hartree--Fock determinant (Fig.~\ref{fig:workflow}(d)), and the LUCJ circuit built from the transcorrelated distinguishable cluster doubles (DCD) amplitudes\cite{kats2013dcd} samples the relevant excited determinants more often. We use DCD because coupled cluster fails for Hubbard rings at intermediate and strong interaction\cite{paldus1984polyene,piecuch1990polyene,bulik2015ccd0,chongder2026pite}, whereas DCD has a solution for every system and interaction strength studied here and, for the electron gas, is more accurate than coupled-cluster doubles with and without transcorrelation\cite{liao2021tcPeriodicCC}. In the diagonalization stage, the negative parameter $J_{\mathrm{proj}}$ fixed by the projected condition\cite{wahlenstrothman2015,dobrautz2019hubbardtc} makes the ground state compact\cite{dobrautz2019hubbardtc,ammar2024compactificationTC}. This addresses the second bottleneck of SQD, the classical diagonalization\cite{shirakawa2027closedloop,walkup2026gpu,golts2026eigensolvers}, since a compact ground state needs fewer determinants, and thus a smaller subspace, for a given accuracy. A unitary transformation of the Hamiltonian that concentrates the ground-state weight on few basis states was recently proposed for the same purpose\cite{xu2026filter}. Transcorrelated Hamiltonians have been used before in variational and imaginary-time quantum algorithms, where they allow shallower circuits or fewer qubits for a given accuracy\cite{mcardle2020tcqc,motta2020tcqc,kumar2022tcqc,sokolov2023exacttc,dobrautz2024tchardware,magnusson2024tcqc}, their cost in fault-tolerant quantum eigenvalue estimation has been analyzed\cite{feniou2026realspace,uvarov2026qeve,hong2026tcconditioning}, and Corbett and Miyake prepared a transcorrelated momentum-space state of the two-dimensional Hubbard model on a quantum computer\cite{corbett2026tcqc}.

In this work, we develop a hybrid strategy, transcorrelated sample-based quantum diagonalization (TC-SQD), that combines transcorrelation, coupled-cluster-initialized LUCJ sampling and SQD, and test it on periodic Hubbard rings and two-dimensional clusters, in simulations and on IBM quantum hardware. TC-SQD addresses both bottlenecks of SQD with the same exact transformation at two values of the Jastrow parameter, and without heuristic enlargement of the sampled space. The TC sampling state counteracts the concentration of the LUCJ distribution on the Hartree--Fock determinant, and the compact Hamiltonian in the diagonalization stage reduces the subspace needed for a given accuracy. Our results show an improvement over the non-transcorrelated formulation, including for comparatively large Hubbard systems. On the same sampled determinants, the compact Hamiltonian lowers the energy error by about an order of magnitude, in simulations and on hardware for up to 22 sites. With noiseless circuits, the TC sampling state reaches a given accuracy with fewer shots, while on current hardware circuit noise reduces this gain for the larger systems. More broadly, this work illustrates how an exact but nonunitary reformulation of a many-body problem can be significantly more favorable for quantum-classical sampling algorithms than its original Hermitian form. Since both stages of the workflow already work with a non-Hermitian Hamiltonian, it can also be applied to other non-Hermitian problems, such as transport or open quantum systems.

The remainder of this paper is organized as follows: In Sec.~\ref{sec:methods} we summarize SQD, the UCJ circuits and the Hubbard model in the momentum basis, introduce the TC Hamiltonian, and describe TC-SQD with the choice of the two Jastrow parameters. Section~\ref{sec:compdetails} gives the computational details. In Sec.~\ref{sec:results} we present and discuss the results of TC-SQD, and first show how the compact Hamiltonian improves the diagonalization stage, and then how the TC state improves the sampling stage, from exact ground states over noiseless circuits to IBM hardware. We conclude in Sec.~\ref{sec:conclusion}.

\section{Theory and methods}
\label{sec:methods}

\subsection{Sample-based quantum diagonalization}
\label{sec:sqd}

\begin{figure*}[htb]
{\centering
\includegraphics[width=\textwidth]{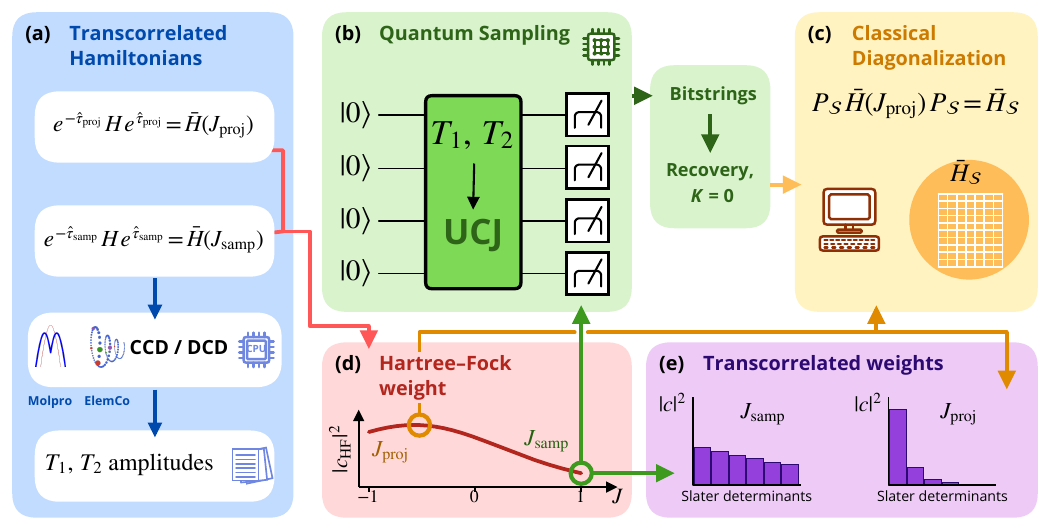}
\par}
\caption{Workflow of TC-SQD.
\textbf{(a)} TC Hamiltonians are constructed for two values of the Jastrow parameter, \(J_{\mathrm{proj}}\)
and \(J_{\mathrm{samp}}\), and the coupled-cluster amplitudes of \(\bar{H}(J_{\mathrm{samp}})\) are computed classically.
\textbf{(b)} The amplitudes parameterize the UCJ circuit, whose measurement yields bitstrings distributed according to
\(P(x)=|\langle x|\Psi_{\mathrm{UCJ}}\rangle|^2\).
\textbf{(c)} The sampled configurations define the subspace onto which \(\bar{H}(J_{\mathrm{proj}})\) is projected and
diagonalized.
\textbf{(d)} Transcorrelation redistributes the ground-state weight over the determinant support: the Hartree--Fock
weight is largest near \(J_{\mathrm{proj}}\) and decreases towards \(J_{\mathrm{samp}}\).
\textbf{(e)} The resulting determinant weights, compact at \(J_{\mathrm{proj}}\) and spread at \(J_{\mathrm{samp}}\).}
\label{fig:workflow}
\end{figure*}

In SQD\cite{kanno2023qsci,robledomoreno2024sqd}, the quantum device is used to generate a determinant distribution, and the Hamiltonian is projected onto the sampled subspace and diagonalized classically. Under the Jordan--Wigner mapping, each computational basis state $|\mathbf{x}\rangle$, with $\mathbf{x}\in\{0,1\}^{2M}$, corresponds to a Slater determinant. A parametrized circuit $\hat{U}(\boldsymbol{\theta})$ (here, a local unitary cluster Jastrow ansatz) prepares the state $|\Psi(\boldsymbol{\theta})\rangle = \hat{U}(\boldsymbol{\theta})|\Phi_{\mathrm{HF}}\rangle$, which is measured $N_{\mathrm{shots}}$ times in the computational basis (Fig.~\ref{fig:workflow}(b)), yielding a set of bitstrings $\tilde{\mathcal{X}} = \{\mathbf{x}^{(i)}\}_{i=1}^{N_{\mathrm{shots}}}$ sampled from
\begin{equation}
p(\mathbf{x}) = \left|\langle \mathbf{x} | \Psi(\boldsymbol{\theta}) \rangle\right|^{2}.
\label{eq:sampling}
\end{equation}
The subspace \(\mathcal S\) is spanned by the distinct bitstrings with the correct numbers of \(\alpha\) and \(\beta\) electrons. In this work, we do not form products of sampled \(\alpha\) and \(\beta\) strings or add determinants in any other heuristic way, so that \(\mathcal S\) is built only from the measured bitstrings. For the noisy simulations and the hardware data, we first apply the self-consistent configuration recovery procedure of Robledo-Moreno et al.\cite{robledomoreno2024sqd,qiskitsqd2024}, in which the measured bitstrings are interpreted as noisy Slater determinants, with \(x_{p\sigma}\in\{0,1\}\) the occupation of spin-orbital \((p,\sigma)\). Since the Hamiltonian conserves particle number separately in the two spin sectors, noiseless samples would satisfy
\begin{equation}
N_{\mathbf{x},\sigma}=\sum_p x_{p\sigma}=N_\sigma,
\qquad \sigma\in\{\alpha,\beta\}.
\label{eq:Nconstraint}
\end{equation}
Noise violates this constraint. Rather than discarding the faulty bitstrings, configuration recovery repairs them probabilistically from a current estimate of the average orbital occupations \(\mathbf{n}^{(r)}=\{n^{(r)}_{p\sigma}\}_{p,\sigma}\), flipping bits with probabilities monotonic in the discrepancy between the observed bit and the estimated occupation, and iterating to self-consistency.

The Hamiltonian is projected onto \(\mathcal S\) (Fig.~\ref{fig:workflow}(c)),
\begin{equation}
\hat{H}_{\mathcal{S}} = \hat{P}_{\mathcal{S}}\,\hat{H}\,\hat{P}_{\mathcal{S}}, \qquad
\hat{P}_{\mathcal{S}} = \sum_{\mathbf{x}\in\mathcal{S}} |\mathbf{x}\rangle\langle\mathbf{x}|,
\label{eq:projection}
\end{equation}
and diagonalized in this subspace. The accuracy of the method therefore depends on whether the sampled distribution has sufficient support on the determinants that dominate the ground-state wavefunction, while its classical cost is governed by the number of determinants in \(\mathcal{S}\).

\subsection{Unitary cluster Jastrow circuits}
\label{sec:ucj_circuits}

The UCJ ansatz of Matsuzawa and Kurashige\cite{matsuzawa2020jastrow} provides a compact and physically motivated way of generating correlated electronic states\cite{motta2023lucj}. In its general form, it is written as a product of $n_{\mathrm{reps}}$ layers,
\begin{equation}
|\Psi_{\mathrm{UCJ}}\rangle
=
\prod_{m=1}^{n_{\mathrm{reps}}}
\mathcal U_m
e^{i\mathcal J_m}
\mathcal U_m^\dagger
|\Phi_0\rangle ,
\label{eq:ucj_general}
\end{equation}
where $|\Phi_0\rangle$ is the reference state, typically the Hartree--Fock state, $\mathcal U_m$ is an orbital rotation, and $\mathcal J_m$ is a diagonal Coulomb, or Jastrow, operator. The parameters are initialized from coupled-cluster amplitudes\cite{purvis1982ccsd}: the doubles generator, built from the doubles cluster operator $T_2$, is written in double-factorized form,
\begin{equation}
T_2-T_2^\dagger
=
i
\sum_{m=1}^{n_{\mathrm{reps}}}
\mathcal U_m
\mathcal J_m
\mathcal U_m^\dagger ,
\label{eq:t2_df}
\end{equation}
and a first-order Trotter approximation of its exponential gives the product of Eq.~\eqref{eq:ucj_general}\cite{matsuzawa2020jastrow,motta2023lucj} (Supplementary Material, Sec.~\ref{sec:ucj_df}).

In the all-to-all UCJ ansatz, the Jastrow matrices $J^{(m),\sigma\tau}$ can contain non-zero entries for generic pairs of orbitals, which requires long-range two-qubit gates or additional fermionic SWAP networks on near-term hardware\cite{motta2023lucj}. The local UCJ ansatz, LUCJ, restricts them to the orbital pairs allowed by the hardware connectivity\cite{motta2023lucj}. In our LUCJ circuits we keep the opposite-spin pairs \((p,p)\) of each orbital and drop the same-spin terms, whose fitted values are negligible for all amplitudes used here.

We performed classical simulations in both regimes, using UCJ as a more expressive benchmark and LUCJ as the hardware-oriented ansatz. On hardware, we focused on LUCJ because its restricted connectivity leads to shallower circuits and avoids the need for all-to-all qubit interactions. For LUCJ we use $n_{\mathrm{reps}}=1$, also in the simulations,
\begin{equation}
|\Psi_{\mathrm{LUCJ}}^{(1)}\rangle
=
\mathcal U_1
e^{i\mathcal J_1}
\mathcal U_1^\dagger
|\Phi_0\rangle ,
\label{eq:ucj_state}
\end{equation}
whose orbital rotation and Jastrow matrix are fitted to the $t_2$ amplitudes by the regularized compressed factorization of Ref.~\cite{lin2026lucjinit} as implemented in ffsim~\cite{sung2026ffsim}. The UCJ circuit keeps all terms of the factorization and serves as the ideal circuit.

\subsection{Hubbard model}
\label{sec:hubbard}

In this work, we study the repulsive single-band Fermi-Hubbard Hamiltonian
\begin{equation}
\hat{H}
=
-t \sum_{\langle i,j\rangle,\sigma}
\left(
a^\dagger_{i\sigma} a_{j\sigma}
+
a^\dagger_{j\sigma} a_{i\sigma}
\right)
+
U \sum_i n_{i\uparrow} n_{i\downarrow},
\label{eq:hubbard_realspace}
\end{equation}
where \(a^{(\dagger)}_{i\sigma}\) annihilates (creates) an electron with spin \(\sigma\) on lattice site \(i\), \(n_{i\sigma}=a^\dagger_{i\sigma}a_{i\sigma}\), \(t\) is the nearest-neighbor hopping amplitude, and \(U\geq 0\) is the on-site interaction strength. We consider rings of 6 to 22 sites, the \(3\times4\) lattice and a tilted 18-site cluster~\cite{dobrautz2019hubbardtc}, all at half filling and in the sector with \(S_z=0\) and zero total momentum (Table~\ref{tab:systems}).

For a translationally invariant lattice with \(N_s\) sites and periodic boundary conditions, the Fourier transformation
\begin{equation}
a_{i\sigma}
=
\frac{1}{\sqrt{N_s}}
\sum_{\mathbf k} e^{i\mathbf{k}\cdot\mathbf{R}_i} c_{\mathbf{k}\sigma}
\label{eq:fourier}
\end{equation}
gives
\begin{equation}
\hat{H}
=
\sum_{\mathbf{k},\sigma}
\varepsilon_{\mathbf k}\, c^\dagger_{\mathbf{k}\sigma} c_{\mathbf{k}\sigma}
+
\frac{U}{2N_s}
\sum_{\mathbf{p},\mathbf{q},\mathbf{k},\sigma}
c^\dagger_{\mathbf{p}-\mathbf{k},\sigma}
c^\dagger_{\mathbf{q}+\mathbf{k},\bar\sigma}
c_{\mathbf{q}\bar\sigma}
c_{\mathbf{p}\sigma},
\label{eq:hubbard_kspace}
\end{equation}
where \(\varepsilon_{\mathbf k}=-2t\sum_{d}\cos k_d\) denotes the dispersion relation of the underlying lattice and \(\bar\sigma\) the spin opposite to \(\sigma\).

We work in the momentum-space determinant basis throughout this work. Each qubit therefore encodes the occupation of a momentum spin-orbital, the bitstrings sampled in the SQD workflow are momentum-space determinants, and only those with zero total momentum enter the subspace \(\mathcal S\) of Sec.~\ref{sec:sqd}. Besides making total momentum an explicit conserved quantum number, this representation provides the Fermi-sea/Hartree--Fock determinant used as the reference for the coupled-cluster calculations introduced below. Previous work on the transcorrelated Hubbard model has shown that the right ground-state eigenvector of the similarity-transformed Hamiltonian can become strongly compactified in this basis, particularly in the low- to intermediate-interaction regime~\cite{dobrautz2019hubbardtc}. More recently, momentum-space representations have also been found to improve the convergence of sample-based quantum diagonalization for Hubbard systems using coupled-cluster-initialized sampling states~\cite{Nogaki2026}, and a comparison of single-particle bases for the Hubbard ladder found the momentum basis to give the most compact sampled representation at weak interaction~\cite{leicester2026basis}.

\subsection{Transcorrelated Hubbard Hamiltonian}
\label{sec:tc_ham}

In this work we use a non-Hermitian version of the Hubbard Hamiltonian, obtained through the similarity transformation
\begin{equation}
\bar{H}(J)=e^{-\hat{\tau}}\hat{H}e^{\hat{\tau}}
\label{eq:tc_ham}
\end{equation}
with a Gutzwiller-type correlator\cite{gutzwiller1963,gutzwiller1965}
\begin{equation}
\hat{\tau}
=
J \sum_i n_{i\uparrow} n_{i\downarrow}.
\label{eq:tau}
\end{equation}
Because the transformation is nonunitary, \(\bar{H}\) is non-Hermitian, but it is isospectral to the original Hamiltonian \(\hat{H}\), so the exact eigenvalues are unchanged\cite{boys1969transcorrelated,dobrautz2019hubbardtc,ammar2023tcSCI}. Since \(\hat{\tau}\) commutes with the interaction, only the hopping is dressed, and in the momentum basis\cite{dobrautz2019hubbardtc}
\begin{align}
\bar{H}(J)
={}&
\sum_{\mathbf k,\sigma}\varepsilon_{\mathbf k}\,n_{\mathbf k\sigma}
\nonumber\\
&+\frac{1}{N_s}\sum_{\mathbf p,\mathbf q,\mathbf k,\sigma}\omega(J,\mathbf p,\mathbf k)\,
c^\dagger_{\mathbf p-\mathbf k,\sigma}c^\dagger_{\mathbf q+\mathbf k,\bar\sigma}c_{\mathbf q\bar\sigma}c_{\mathbf p\sigma}
\nonumber\\
&+\hat H_3(J),
\label{eq:tc_kspace}
\end{align}
with \(\omega(J,\mathbf p,\mathbf k)=U/2+(e^{J}-1)\,\varepsilon_{\mathbf p-\mathbf k}+(e^{-J}-1)\,\varepsilon_{\mathbf p}\), where \(\hat H_3(J)\) is a three-body term proportional to \(\cosh J-1\), given in full together with the derivation in the Supplementary Material, Sec.~\ref{sec:tc_derivation}. Compared with Eq.~\eqref{eq:hubbard_kspace}, the transformation modifies the two-body interaction and adds a three-body term.

In the momentum basis the right ground-state eigenvector of \(\bar{H}(J)\) becomes strongly compactified near an optimal negative \(J\), and for the two-dimensional Hubbard model it is dominated by the Hartree--Fock determinant up to intermediate interaction strengths\cite{dobrautz2019hubbardtc}. The same compactification of the determinant expansion underlies the efficiency of transcorrelated FCIQMC\cite{dobrautz2019hubbardtc}, selected configuration interaction\cite{ammar2024compactificationTC}, the density matrix renormalization group\cite{baiardi2020tcdmrg} and quantum imaginary-time evolution\cite{sokolov2023exacttc}. For positive \(J\) the opposite happens, and the weight moves from the Hartree--Fock determinant onto other determinants (Fig.~\ref{fig:workflow}(d,e)).

\subsection{Transcorrelated sample-based quantum diagonalization}
\label{sec:tcsqd}

In TC-SQD, the compact and the spread regime of Sec.~\ref{sec:tc_ham} (Fig.~\ref{fig:workflow}(e)) serve the two stages of SQD (Sec.~\ref{sec:sqd}), which have opposite requirements. In the sampling stage (Fig.~\ref{fig:workflow}(a,b)), \(\bar{H}\) determines the distribution from which determinants are drawn, through the coupled-cluster amplitudes derived from it. This stage is the first bottleneck of SQD. A compact state samples poorly here, because most shots return the Hartree--Fock determinant and few new determinants are found\cite{reinholdt2025qscilimits,fujimoto2026hf}. In the projection stage (Fig.~\ref{fig:workflow}(c)), \(\bar{H}\) is diagonalized in the sampled determinant basis, and a compact eigenvector is captured by fewer determinants, so that a smaller subspace gives the same accuracy. This matters because the classical diagonalization is the second bottleneck of SQD, and the number of determinants it needs for the Hubbard model grows exponentially with the lattice size\cite{gaberle2026sqdhubbard}. Since the two stages communicate only through the set of sampled determinants, nothing forces a single value of \(J\) to serve both, and we sample at \(J_{\mathrm{samp}}>0\), where the state is spread, and diagonalize at \(J_{\mathrm{proj}}<0\), where it is compact (Fig.~\ref{fig:workflow}(d)). In this way, one exact similarity transformation with a physically motivated correlator addresses both bottlenecks of SQD, without heuristic enlargement of the sampled space.

For the sampling stage, the UCJ state of Sec.~\ref{sec:ucj_circuits} is informed by amplitudes obtained from a classical coupled-cluster calculation (Fig.~\ref{fig:workflow}(a)),
\begin{equation}
|\Phi_{\mathrm{CC}}\rangle
=
e^{\hat{T}_1+\hat{T}_2}
|\Phi_{\mathrm{HF}}\rangle,
\label{eq:cc_ref}
\end{equation}
performed on the transcorrelated Hamiltonian $\bar{H}(J_{\mathrm{samp}})$ and, for comparison, on \(\hat H\). We use distinguishable cluster doubles (DCD)\cite{kats2013dcd}, which, unlike coupled-cluster doubles, has a physical solution for every system and interaction strength studied here, also where the UCJ circuit built from coupled-cluster amplitudes fails (Supplementary Material, Sec.~\ref{app:ccd_dcd}), and whose amplitudes initialize the UCJ circuit in the same way.

This requires a solver that standard implementations do not provide: $\bar{H}$ is non-Hermitian and, unlike the Hamiltonians coupled cluster is normally formulated for, contains three-body terms\cite{schraivogel2021tcccsd,christlmaier2023xtc}. We retain the three-body terms exactly and solve the resulting TC-DCD equations with a momentum-space Hubbard module that we implemented in ElemCo.jl\cite{kats2026elemco}. Transcorrelated CCSD and DCSD\cite{kats2014dcsd} are also available in a version of the Molpro software adapted for this purpose\cite{werner2020molpro,schraivogel2021tcccsd}.

\begin{table}[tb]
\caption{Systems studied, all at half filling with \(S_z=0\) and zero total momentum, with the compact parameter \(J_{\mathrm{proj}}\) from Eq.~\eqref{eq:Jopt_HF} and the sampling parameter \(J_{\mathrm{samp}}\), listed in the order of the \(U/t\) values. The number of qubits is \(2N_s\).}
\label{tab:systems}
\begin{ruledtabular}
\begin{tabular}{lcccc}
System & \(N_s\) & \(U/t\) & \(J_{\mathrm{proj}}\) & \(J_{\mathrm{samp}}\) \\
\hline
Ring & 6 & 1, 3, 5 & \(-0.182\), \(-0.524\), \(-0.819\) & 1.0 \\
Ring & 10 & 1, 3, 5 & \(-0.184\), \(-0.530\), \(-0.828\) & 1.0 \\
Ring & 14 & 1, 3, 5 & \(-0.185\), \(-0.532\), \(-0.830\) & 1.0 \\
Ring & 18 & 1, 3 & \(-0.185\), \(-0.532\) & 0.900, 0.975 \\
Ring & 22 & 1, 3 & \(-0.185\), \(-0.533\) & 0.8375, 0.9125 \\
\(3\times4\) & 12 & 1, 3, 5 & \(-0.145\), \(-0.421\), \(-0.668\) & 1.0 \\
Tilted & 18 & 1, 3 & \(-0.136\), \(-0.400\) & 1.0 \\
\end{tabular}
\end{ruledtabular}
\end{table}

In ab initio applications, the three-body terms are usually approximated. The most common choice is the \(x\)TC approximation, which folds their normal-ordered contributions with respect to a reference into an effective two-body Hamiltonian\cite{christlmaier2023xtc,liao2021tcPeriodicCC,liao2026isdf}, and an alternative neglects the three-body integrals with six distinct indices\cite{dobrautz2022onepar}. For atoms and molecules these approximations are accurate\cite{christlmaier2023xtc,schraivogel2023tccc2,dobrautz2022onepar,haupt2023jastrow}, and so is the normal-ordered treatment of the three-body terms for the uniform electron gas\cite{liao2021tcPeriodicCC}. We did not follow this route for the Hubbard model, because there \(x\)TC introduces large errors at the larger \(J\) of the sampling source, and the \(x\)TC-DCD equations have no solution at \(J_{\mathrm{samp}}=1.0\) (Supplementary Material, Sec.~\ref{app:xtc}).

A positive \(J\) moves weight of the right eigenvector away from the Hartree--Fock determinant, and the more so the larger it is (Fig.~\ref{fig:workflow}(d)). We solve the TC-DCD equations for increasing \(J\), starting from \(J=0\) and using the solution at each \(J\) as the start for the next, up to \(J_{\mathrm{samp}}=1.0\). We chose this value from preliminary calculations as a trade-off between the spreading of the state and the numerical stability of the TC-DCD equations, which decreases as the non-Hermitian part of \(\bar{H}(J)\) grows with \(J\). For the 18- and 22-site rings, where the equations stop converging below \(J=1.0\), we use the largest value reached (Table~\ref{tab:systems}).

Of the resulting amplitudes only \(T_2\) is relevant here: \(T_1\) encodes orbital relaxation and determinant mixing, and vanishes identically for the Hubbard model by momentum conservation. The \(T_2\) amplitudes carry the dominant pair-correlation structure and initialize the UCJ parameters. Measuring the state of Eq.~\eqref{eq:ucj_state} in the computational basis (Fig.~\ref{fig:workflow}(b)) yields the determinant distribution of Eq.~\eqref{eq:sampling}, from which SQD assembles the configuration pool, refined into the set \(\mathcal{S}\) by configuration recovery (Sec.~\ref{sec:sqd}).

For the projection stage, we fix \(J\) with the projected condition of Ref.~\cite{dobrautz2019hubbardtc} for the Hartree--Fock determinant (see also Refs.~\cite{wahlenstrothman2015,neuscamman2011,wahlenstrothman2016}),
\begin{equation}
\langle \Phi_{\mathrm{HF}}|
\big(\hat{\tau}-\langle \hat{\tau}\rangle_{\mathrm{HF}}\big)
\bar{H}(J)
|\Phi_{\mathrm{HF}}\rangle
=0,
\label{eq:Jopt_HF}
\end{equation}
with \(\langle \hat{\tau}\rangle_{\mathrm{HF}}=\langle \Phi_{\mathrm{HF}}|\hat{\tau}|\Phi_{\mathrm{HF}}\rangle\). It requires the fluctuation of \(\hat{\tau}\) about its Hartree--Fock value to have vanishing overlap with \(\bar{H}(J)|\Phi_{\mathrm{HF}}\rangle\). We use its root, which is negative for all systems studied here, as \(J_{\mathrm{proj}}\) (Fig.~\ref{fig:workflow}(d), Table~\ref{tab:systems}).

We project \(\bar{H}(J_{\mathrm{proj}})\) onto \(\mathcal S\) as in Eq.~\eqref{eq:projection} (Fig.~\ref{fig:workflow}(c)) and compute the eigenvalue with the lowest real part and its right eigenvector with a non-Hermitian Davidson method~\cite{davidson1975,hirao1982}. The matrix elements are evaluated with a standalone Fortran library~\cite{tcsqdlib} that we developed for this purpose and validated against the transcorrelated Hubbard implementation of the FCIQMC code NECI~\cite{guther2020neci}. For comparison, we also diagonalize \(\hat H\) in the same subspace.

For the non-Hermitian \(\bar{H}(J_{\mathrm{proj}})\), the configuration recovery of Sec.~\ref{sec:sqd} needs one adaptation. The occupations enter the recovery as probabilities and must lie in \([0,1]\). We take them from the right eigenvector \(\psi_R\) of the projected \(\bar{H}(J_{\mathrm{proj}})\),
\begin{equation}
n_{p\sigma}
=\frac{\langle\psi_R|\hat n_{p\sigma}|\psi_R\rangle}
      {\langle\psi_R|\psi_R\rangle}
\in[0,1],
\label{eq:occ_RR}
\end{equation}
which is the state represented in the subspace. The biorthogonal estimate \(\langle\psi_L|\hat n_{p\sigma}|\psi_R\rangle/\langle\psi_L|\psi_R\rangle\) with the left eigenvector \(\psi_L\) is not an expectation value in a single state, can lie outside \([0,1]\), and therefore cannot be used.

Since \(\bar{H}(J_{\mathrm{proj}})\) is not Hermitian, its projected eigenvalue is not an upper bound to the exact energy, and its error can have either sign (Supplementary Material, Sec.~\ref{app:signed}).

\section{Computational details}
\label{sec:compdetails}

The TC-DCD equations are solved in steps of \(\Delta J=0.05\), which are halved down to 0.0125 near the point where they stop converging. The compact parameter \(J_{\mathrm{proj}}\) follows from Eq.~\eqref{eq:Jopt_HF}. The projected eigenvalue problems are converged to a residual norm below \(10^{-7}\,t\), and the configuration recovery runs for three iterations. Reference energies come from the Bethe ansatz~\cite{lieb1968hubbard1d} for the rings and from exact diagonalization in the zero-momentum sector for the \(3\times4\) and tilted 18-site clusters.

In the exact-sampling calculations, determinants are drawn directly from the exact right ground state of \(\bar{H}(J_{\mathrm{samp}})\) in the zero-momentum sector of the 6-site ring. Noiseless circuit sampling uses statevector simulations with ffsim~\cite{sung2026ffsim}, with five independent sampling runs per shot budget.

The hardware runs shown here were performed on the IBM processors \texttt{ibm\_chicago}, \texttt{ibm\_boston} and \texttt{ibm\_phoenix}, with circuits transpiled and executed with Qiskit\cite{javadiabhari2024qiskit}. The LUCJ parameters are fitted with ffsim's regularization \(10^{-3}\) or with a quadratic penalty of weight \(10^{-2}\) on the Jastrow matrix. The \(\alpha\) and \(\beta\) orbitals are placed on two chains of qubits connected by the couplers that the opposite-spin Jastrow terms need. In the first runs the orbital order along the chains was fixed, in the later runs it was left free and the layout was chosen for the largest estimated success probability on the calibration of the day (Supplementary Material, Sec.~\ref{app:layout}). These runs, with device, fit and shot budgets, are listed in Table~\ref{tab:hwruns} of the Supplementary Material. XY4 dynamical decoupling is applied during idle periods, and no twirling or other error mitigation is used besides the configuration recovery.

\begin{figure}[!t]
\includegraphics[width=\columnwidth]{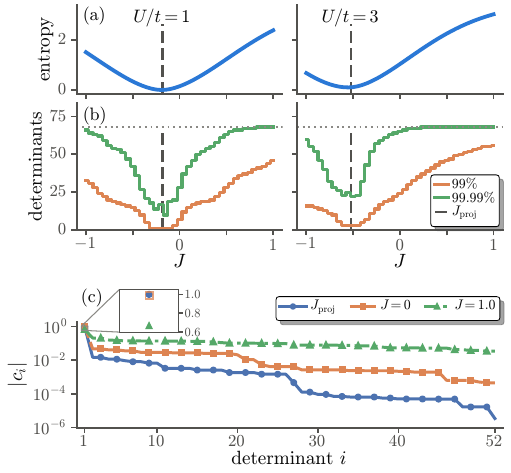}
\caption{(a)~Shannon entropy of the determinant weights of the exact right ground state of \(\bar{H}(J)\) and (b)~number of determinants, taken in order of decreasing weight, needed to reach \(99\%\) and \(99.99\%\) of the total weight, for \(L=6\) at \(U/t=1\) (left) and \(3\) (right). The dotted horizontal line marks the dimension of the \(K=0\) space and the dashed vertical line \(J_{\mathrm{proj}}\). (c)~Magnitudes \(|c_i|\) of the \(K=0\) coefficients, in decreasing order, of the UCJ state at \(U/t=1\) initialized with the DCD amplitudes of \(\bar{H}(J)\) at \(J=J_{\mathrm{proj}}\), \(0\) and \(1.0\). The inset shows the Hartree--Fock coefficient \(|c_1|\) on a linear scale. The UCJ state has no weight on the remaining 16 determinants, which have odd excitation rank (Supplementary Material, Sec.~\ref{app:ccucj}).}
\label{fig:opt_j_entropy}
\end{figure}

\begin{figure*}[!t]
{\centering
\includegraphics[width=\textwidth]{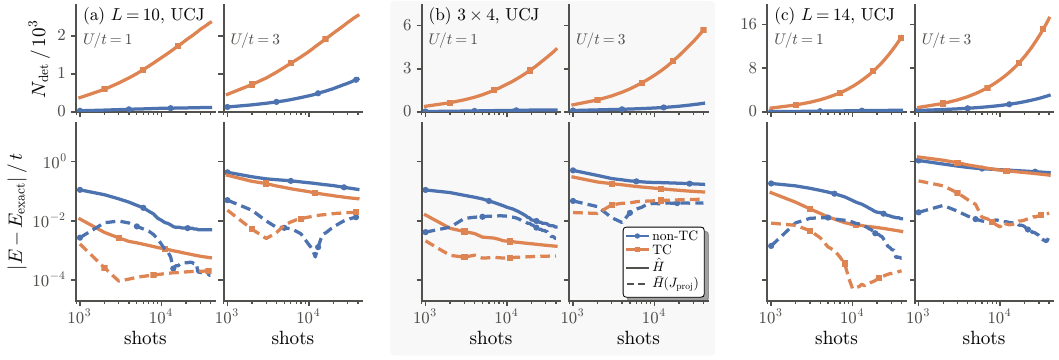}
\par}
\addtocounter{figure}{1}\caption{Noiseless sampling from the UCJ circuit for (a) \(L=10\), (b) the \(3\times4\) lattice and (c) \(L=14\), at \(U/t=1\) and \(3\). The circuits are initialized with the DCD amplitudes of \(\hat{H}\) (non-TC) or with the TC-DCD amplitudes of \(\bar{H}(J_{\mathrm{samp}}=1.0)\) (TC). The upper panels show the number \(N_{\mathrm{det}}\) of distinct \(K=0\) determinants, the lower panels the absolute error of the projected energy of \(\hat{H}\) (solid) and \(\bar{H}(J_{\mathrm{proj}})\) (dashed). Lines are means over five sampling runs.}
\label{fig:noiseless_circuits}
\end{figure*}

\begin{figure}[!t]
\includegraphics[width=\columnwidth]{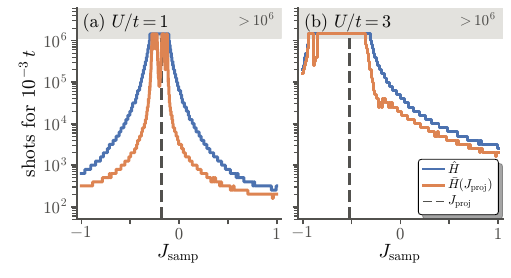}
\addtocounter{figure}{-2}\caption{Number of shots needed to reach an accuracy of \(10^{-3}\,t\) when determinants are sampled from the exact right ground state of \(\bar{H}(J_{\mathrm{samp}})\), for \(L=6\) at \(U/t=1\) (a) and \(3\) (b). Plotted is the smallest budget from which the median absolute error of the projected energy of \(\hat{H}\) (blue) or \(\bar{H}(J_{\mathrm{proj}})\) (orange) over 200 trials stays below \(10^{-3}\,t\). The dashed line marks \(J_{\mathrm{proj}}\) and the grey area budgets above \(10^{6}\).}
\label{fig:shots_needed}
\end{figure}
\addtocounter{figure}{1}

\section{Results and discussion}
\label{sec:results}
\subsection{The compact Hamiltonian}
\label{sec:res_compact}

Figure~\ref{fig:opt_j_entropy}(a,b) shows how the transformation changes the exact right ground state of \(\bar{H}(J)\) at \(L=6\). Panel (a) gives its Shannon entropy, \(S=-\sum_i p_i\ln p_i\), with the weights \(p_i=|c_i|^2\) of the normalized right eigenvector. A small entropy means that the weight is concentrated on few determinants. The entropy is smallest close to \(J_{\mathrm{proj}}\) and grows for larger \(J\), until at \(J=1.0\) the state is spread over the whole \(K=0\) space.

Panel (b) shows how many determinants, taken in order of decreasing weight, are needed to reach a given fraction of the total weight. At \(U/t=1\) the ground state of \(\hat{H}\) is already dominated by the Hartree--Fock determinant, and the transformation reduces the number of determinants needed for \(99.99\%\) of the weight by less than a factor of two. At \(U/t=3\) the ground state of \(\hat{H}\) needs almost all 68 determinants to reach \(99.99\%\) of the weight, the right eigenvector of \(\bar{H}(J_{\mathrm{proj}})\) about a third of them. The compactness gained by the transformation thus grows with the interaction, as the ground state of \(\hat{H}\) spreads over more determinants. A subspace of a given size therefore captures a larger part of the right eigenvector of \(\bar{H}(J_{\mathrm{proj}})\) than of the ground state of \(\hat{H}\). With exact sampling, a scan over both parameters places the smallest errors at a target close to \(J_{\mathrm{proj}}\) (Supplementary Material, Sec.~\ref{app:landscape}).

In the subspaces sampled from quantum circuits, the error of \(\bar{H}(J_{\mathrm{proj}})\) is smaller than that of \(\hat{H}\) on the same samples in all our simulations and hardware runs. The median factor is about 9 for the noiseless circuits (Fig.~\ref{fig:noiseless_circuits}) and about 15 on hardware (Fig.~\ref{fig:hw_bars}).

Because \(\bar{H}(J_{\mathrm{proj}})\) is not Hermitian, its projected eigenvalue is not an upper bound to the exact energy (Sec.~\ref{sec:tcsqd}). Its error can change sign as the subspace grows, mainly while the subspace is still small, where some energies lie below the exact one (Supplementary Material, Sec.~\ref{app:signed}). The error therefore does not decrease monotonically with the number of shots, and convergence has to be judged from the stability with respect to the number of samples and across repeated runs.

\subsection{The TC sampling state}
\label{sec:res_sampling}

\begin{figure*}[!t]
{\centering
\includegraphics[width=\textwidth]{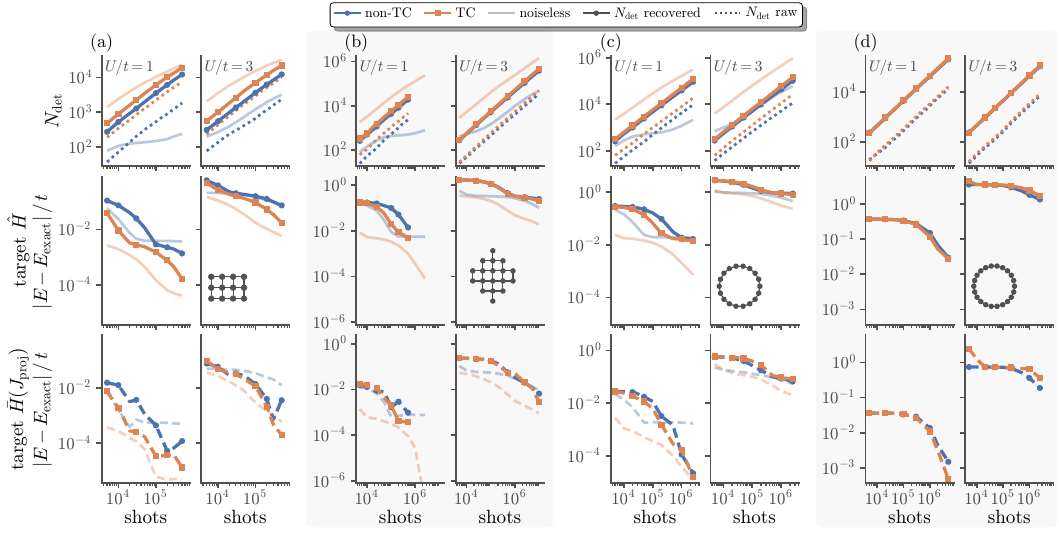}
\par}
\caption{Sample-based diagonalization on IBM hardware for (a)~the \(3\times4\) lattice on \texttt{ibm\_boston}, (b)~the 18-site tilted cluster, (c)~the \(L=18\) ring and (d)~the \(L=22\) ring on \texttt{ibm\_chicago}, sketched in the middle panels. The upper row shows the number \(N_{\mathrm{det}}\) of distinct \(K=0\) determinants after configuration recovery (solid) and in the raw samples (dotted), the middle and lower rows the absolute error of the projected energy of \(\hat{H}\) and \(\bar{H}(J_{\mathrm{proj}})\) after recovery, for the non-TC (blue) and TC (orange) sources. Pale lines: the same circuits sampled without noise. The runs are those of Fig.~\ref{fig:hw_bars}, whose bars are the last points of these curves. For the tilted cluster the runs at \(U/t=1\) and 3 are from two different nights, and the \(L=22\) run at \(U/t=3\) was performed on \texttt{ibm\_phoenix}.}
\label{fig:hardware}
\end{figure*}

Figure~\ref{fig:shots_needed} shows the ideal limit of the sampling stage. Determinants are drawn from the exact right ground state of \(\bar{H}(J_{\mathrm{samp}})\), and \(\hat{H}\) or \(\bar{H}(J_{\mathrm{proj}})\) is diagonalized in the span of the distinct determinants. Sampling from the compact state at \(J_{\mathrm{samp}}=J_{\mathrm{proj}}\) is the worst choice. Its weight is so concentrated on the Hartree--Fock determinant that the other determinants are rarely drawn, and an accuracy of \(10^{-3}\,t\) is not reached within \(10^{6}\) shots, except with \(\bar{H}(J_{\mathrm{proj}})\) at \(U/t=1\). Positive \(J_{\mathrm{samp}}\) is the best choice. At \(J_{\mathrm{samp}}=1.0\), \(\bar{H}(J_{\mathrm{proj}})\) reaches \(10^{-3}\,t\) with about an order of magnitude fewer shots than at \(J_{\mathrm{samp}}=0\). At every \(J_{\mathrm{samp}}\) the compact Hamiltonian needs no more shots than \(\hat{H}\), so the most efficient combination samples from the spread state and diagonalizes the compact Hamiltonian.

Figure~\ref{fig:opt_j_entropy}(c) shows the same effect for the UCJ state at \(U/t=1\). Initialized with the TC-DCD amplitudes at \(J=1.0\), its Hartree--Fock coefficient drops to 0.67, against 0.99 with the DCD amplitudes at \(J=0\), and the weight moves to the other determinants. With the amplitudes at \(J_{\mathrm{proj}}\) the state stays almost entirely on the Hartree--Fock determinant.

In earlier transcorrelated studies of the Hubbard model~\cite{wahlenstrothman2015,dobrautz2019hubbardtc}, the Jastrow factor was chosen to absorb part of the correlation into the similarity-transformed Hamiltonian, and thus to bring the ground state closer to the Hartree--Fock determinant. We use the transformation in this sense for the projection stage. For the sampling stage, however, the same choice is the worst one, since a circuit prepared from the compact amplitudes returns the Hartree--Fock determinant in most shots (Fig.~\ref{fig:shots_needed}). In TC-SQD the Jastrow factor is therefore also used in the opposite direction, to spread the state. This is not a random enlargement of the sampled space. The additional determinants come from the amplitudes of a transcorrelated Hamiltonian with the same spectrum as \(\hat{H}\), and thus follow the correlation structure of the original problem. In addition, the TC source changes only the parameters of the circuit and not its structure or depth.

Figure~\ref{fig:noiseless_circuits} shows noiseless sampling from UCJ circuits for \(L=10\), the \(3\times4\) lattice and \(L=14\). The TC source finds many more distinct determinants at both interaction strengths, between 3 and 50 times more at \(4\times10^{4}\) shots. At \(U/t=1\) this lowers the errors of both Hamiltonians by about an order of magnitude. At \(U/t=3\) the TC source still helps the diagonalization of \(\hat{H}\), by up to a factor of two, but not that of \(\bar{H}(J_{\mathrm{proj}})\), whose errors for both sources approach the same value.

The reason is the support of the circuit. In the momentum basis the singles amplitudes vanish, and a UCJ circuit built from doubles alone only reaches determinants with an even number of excitations relative to the Hartree--Fock determinant (Supplementary Material, Sec.~\ref{app:ccucj}). At \(U/t=3\) the determinants with odd excitation rank matter: diagonalizing \(\bar{H}(J_{\mathrm{proj}})\) over all even-rank determinants of \(L=10\) still leaves an error of \(2\times10^{-2}\,t\). Both sources approach this value, and the TC source reaches it first. With exact sampling, which includes the odd ranks, the error of \(\bar{H}(J_{\mathrm{proj}})\) falls well below this value at every \(J_{\mathrm{samp}}\ge0\) (Supplementary Material, Fig.~\ref{fig:ucj_vs_exact}). The limitation therefore lies in the doubles-only initialization of the circuit, not in the TC sampling state.

The spread source matters most when the number of shots is small compared with the dimension of the symmetry sector. This is the regime that larger systems will be in, since the affordable number of shots grows far more slowly than the size of the Hilbert space. In our noiseless simulations of the \(3\times4\) lattice and of \(L=14\), all shot budgets lie far below the dimension of the \(K=0\) space, and at \(U/t=1\) TC-SQD gives the lowest error of the four combinations of source and target at 79 of 80 budgets (Fig.~\ref{fig:noiseless_circuits}). At \(U/t=3\) the non-TC source with the compact Hamiltonian is equally good or better in the noiseless simulations, due to the even-rank limit of the doubles-only circuit discussed above.

The sampling parameter is an empirical choice. We use \(J_{\mathrm{samp}}=1.0\) for all systems, or the largest value reached by the TC-DCD equations, and within the one-parameter Gutzwiller correlator the value of \(J\) is the only handle on the spreading of the state.

\subsection{IBM hardware}
\label{sec:res_hw}

Figure~\ref{fig:hardware} shows the hardware runs for four of the systems as a function of the number of shots. Without noise, the TC circuits give one to two orders of magnitude more distinct determinants than the non-TC circuits (pale lines in the upper row). On hardware this difference remains visible in the raw samples of the \(3\times4\) lattice, whereas for 18 and 22 sites the raw determinant counts of the two sources differ by at most a factor of two. Most shots of these larger circuits are corrupted by noise, and both circuits produce corrupted strings with the right particle numbers and momentum at a similar rate. Configuration recovery then adds a similar number of repaired strings to both sources. That noise increases the diversity of the sampled configurations, to the point where uniform random sampling can reproduce SQD results, was also reported in Ref.~\cite{vanrossum2026sampling}.

The middle and lower rows of Fig.~\ref{fig:hardware} show the resulting errors. For the \(3\times4\) lattice the TC source lowers the errors of both Hamiltonians over the whole shot range. For 18 and 22 sites the two sources give similar errors after recovery, with the TC source ahead by at most a factor of three at the largest budgets, while the same TC circuits without noise reach errors of \(\hat{H}\) that are 5 to 20 times lower at \(U/t=1\). For the non-TC source, whose noiseless state stays close to the Hartree--Fock determinant, the hardware errors at the largest budgets are instead close to or even below the noiseless ones. For both sources, \(\bar{H}(J_{\mathrm{proj}})\) lowers the error by one to three orders of magnitude compared with \(\hat{H}\) on the same determinants.

\begin{figure}[!htb]
\includegraphics[width=\columnwidth]{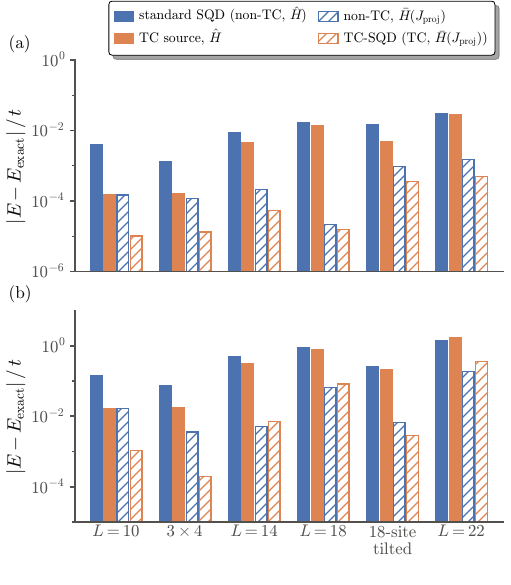}
\caption{Energy errors on IBM hardware after configuration recovery, at \(U/t=1\) (a) and \(U/t=3\) (b). For each system the four bars combine the non-TC (blue) or TC (orange) sampling source with \(\hat{H}\) (solid) or \(\bar{H}(J_{\mathrm{proj}})\) (hatched). The first bar is standard SQD and the last TC-SQD. Shown is, for each system, the run with the largest gain of TC-SQD over standard SQD at its largest shot budget: \(L=10\) (\(10^5\) shots), \(3\times4\) (\(5\times10^5\)), \(L=14\) (\(5\times10^5\)), \(L=18\) (\(2.5\times10^6\)), the 18-site tilted cluster (\(5\times10^5\) at \(U/t=1\) and \(10^7\) at \(U/t=3\)) and \(L=22\) (\(5\times10^6\) at \(U/t=1\) and \(2.5\times10^6\) at \(U/t=3\)).}
\label{fig:hw_bars}
\end{figure}

Figure~\ref{fig:hw_bars} summarizes all hardware runs, including \(L=10\) and \(L=14\), at the largest shot budget of each system. In all cases TC-SQD gives a lower error than standard SQD, by a factor between 10 and 1000, and the larger part of this gain comes from the compact Hamiltonian. TC-SQD gives the lowest error of the four combinations for 9 of the 12 points. The TC source adds the most for the smallest circuits, a factor of 27 with \(\hat{H}\) for \(L=10\) and about 8 for the \(3\times4\) lattice at \(U/t=1\), against a factor between 1.1 and 3 for 14 to 22 sites. The compact Hamiltonian alone, applied to the samples of the non-TC source, lowers the error by a factor between 8 and several hundred for all system sizes. On current hardware, the sampling advantage of the TC state is therefore limited to the smaller systems, while the gain of the compact Hamiltonian persists for all systems.

Taken together, our results show that the two stages of SQD profit from opposite values of the Jastrow parameter, and that the two gains are largely independent of each other. The compact Hamiltonian acts only on the determinants that have already been sampled. Its gain therefore does not depend on how the samples were obtained, and \(\bar{H}(J_{\mathrm{proj}})\) gives lower errors than \(\hat{H}\) on the same determinants in the ideal limit, with noiseless circuits and on hardware. The TC source, in contrast, changes which determinants are found, and its gain depends on how well the circuit and the device carry the spread of the state into the samples. It is largest in the ideal limit and at \(U/t=1\), and smaller at \(U/t=3\) and on hardware.

\section{Conclusion}
\label{sec:conclusion}

Sample-based quantum diagonalization relies on a quantum circuit that returns the relevant determinants and on a classical diagonalization in their span. For correlated states both steps are limited. Circuits initialized with coupled-cluster amplitudes return mostly the Hartree--Fock determinant, and the number of determinants needed for a given accuracy grows rapidly with the system size. In this work we have addressed both limitations with one exact similarity transformation of the Hubbard Hamiltonian with a Gutzwiller correlator, used at two values of the Jastrow parameter. A positive \(J_{\mathrm{samp}}\) spreads the state from which the circuit is initialized, through the amplitudes of transcorrelated DCD with exact three-body terms, and a negative \(J_{\mathrm{proj}}\) gives a compact Hamiltonian that is diagonalized in the sampled subspace. We tested this TC-SQD on Hubbard rings with 6 to 22 sites, the \(3\times4\) lattice and an 18-site tilted cluster, in noiseless simulations and on IBM quantum processors with up to 44 qubits.

On the same sampled determinants, the compact Hamiltonian gives a lower error than the original one in all our simulations and hardware runs, typically by about an order of magnitude. In the ideal limit of sampling from the exact ground state, the spread TC state reaches an accuracy of \(10^{-3}\,t\) with about an order of magnitude fewer shots than the non-transcorrelated state. With noiseless UCJ circuits, the TC source finds many more distinct determinants and lowers the errors by about an order of magnitude at \(U/t=1\), while at \(U/t=3\) the gain is limited by the doubles-only initialization, whose circuit reaches only determinants of even excitation rank. On IBM hardware, TC-SQD lowers the error of standard SQD by a factor between 10 and 1000 for all systems up to 22 sites, mostly through the compact Hamiltonian. The advantage of the TC source persists for the smaller circuits, whereas for 18 and 22 sites circuit noise and configuration recovery even it out.

TC-SQD is not tied to the UCJ circuit and can be combined with any other way of sampling determinants, such as the time evolution in sample-based Krylov quantum diagonalization~\cite{yu2025skqd,piccinelli2025sqdrift}. Several extensions follow from these results. More flexible Jastrow correlators, as they are used for molecular systems~\cite{filip2025deterministicJastrow}, would allow a separate control of the compactness of the target and the spreading of the source. A further step is the combination of transcorrelation with spin adaptation. With suitably ordered orbitals, the spin-adapted basis of the graphical unitary group approach~\cite{paldus1974uga,shavitt1977guga} compresses the ground states of Heisenberg and Hubbard lattices and of exchange-coupled transition-metal clusters~\cite{limanni2020compression,dobrautz2022heisenberg}, similar to the compression by transcorrelation used here, and spin-adapted representations reduce the resources of quantum simulations~\cite{gandon2025spinadapted} and the size of the subspaces diagonalized in SQD and QSCI~\cite{barison2026spinsqd,brunander2026saqsci}. For molecules, transcorrelation would then capture the dynamic correlation~\cite{cohen2019tc,christlmaier2023xtc} and the spin-adapted treatment the static correlation~\cite{dobrautz2021stochcasscf,limanni2021fe4s4}. A circuit initialization beyond doubles, which also reaches determinants of odd excitation rank, would address the limit we observe at \(U/t=3\). On hardware, the sampling advantage of the TC state that we find in noiseless simulations can become accessible as the device noise decreases. Finally, since both stages of TC-SQD already work with a non-Hermitian Hamiltonian, the approach can also be applied to other non-Hermitian problems, such as transport or open quantum systems.

\section*{Supplementary Material}

The Supplementary Material contains the momentum-space form of the transcorrelated Hubbard Hamiltonian, the comparison of exact transcorrelation with the xTC approximation in SQD, the comparison of CCD and DCD amplitudes, the construction of the UCJ circuit by double factorization and its effect on momentum conservation, the qubit layout and the list of all hardware runs, the scan of the sampling and target parameters with exact sampling, the support of UCJ states initialized with DCD amplitudes, and the signed error of the compact Hamiltonian.

\begin{acknowledgments}
We thank Andreas Kn\"upfer from the scientific computing core department of CASUS for help with the setup of and access to the virtual machines and computing resources used in this work. We acknowledge funding from the German Federal Ministry of Research, Technology and Space (BMFTR) under the research program Quantensysteme and funding measure Quantum Futur 3 for project No.~13N17229 as well as the Helmholtz Association via the Initiative and Networking Fund for projects No.~VH-NG-21-08 under the Helmholtz Investigator program as well as Projects KA-QUS-02 (qFLOW) and KA-QUS-03 (QT-Batt) under the Helmholtz Quantum Use case call. We gratefully acknowledge the computing time made available to us on the high-performance computers Noctua~2~\cite{bauer2024noctua2} and Otus~\cite{ehtesabi2025otus} at the NHR Center Paderborn Center for Parallel Computing (PC2) (projects hpc-prf-qehpc and hpc-prf-nniap). PC2 is jointly supported by the Federal Ministry of Research, Technology and Space of Germany and the state governments participating in the National High-Performance Computing (NHR) joint funding program (\url{www.nhr-verein.de/en/our-partners}). We acknowledge the use of IBM Quantum services for this work. The views expressed are those of the authors, and do not reflect the official policy or position of IBM or the IBM Quantum team.
\end{acknowledgments}

\section*{Data availability}
The data that support the findings of this article, together with the scripts that reproduce all figures and tables, are openly available~\cite{tcsqddata}. The solver library tcsqd is openly available~\cite{tcsqdlib}.

\section*{Use of AI-assisted tools}
AI tools, in particular Claude (Anthropic), assisted us with the writing and with the development and testing of the simulation, analysis and plotting codes, including the solver library tcsqd, and of the data package. The authors conceived the research, verified all AI-assisted output, and take full responsibility for the content of this manuscript.

\bibliography{references}

\clearpage
\onecolumngrid
\def\SIinmain{}
\makeatletter
\let\@hangfrom@section\SI@hangfrom@section
\let\@sectioncntformat\SI@sectioncntformat
\@removefromreset{equation}{section}
\def\p@subsection{}\def\p@subsubsection{}
\makeatother
\setcounter{section}{0}\setcounter{subsection}{0}\setcounter{equation}{0}\setcounter{figure}{0}\setcounter{table}{0}
\renewcommand{\thesection}{S\arabic{section}}
\renewcommand{\thesubsection}{S\arabic{section}.\arabic{subsection}}
\renewcommand{\theequation}{S\arabic{equation}}
\renewcommand{\thetable}{S\arabic{table}}
\renewcommand{\thefigure}{S\arabic{figure}}
\begin{center}
{\large\bfseries Supplementary Material\par}\vspace{0.3em}
{\bfseries Sample-Based Quantum Diagonalization of Similarity-Transformed Hamiltonians for Strongly Correlated Systems\par}
\end{center}

\ifdefined\SIinmain\else
\maketitle
\vspace{-3em}

\noindent\rule{\textwidth}{0.4pt}
\vspace{0.5em}
\fi

\noindent
This Supplementary Material contains the momentum-space form of the transcorrelated Hubbard Hamiltonian
(Sec.~\ref{sec:tc_derivation}), the comparison of exact transcorrelation with the xTC approximation in SQD
(Sec.~\ref{app:xtc}), the comparison of CCD and DCD amplitudes (Sec.~\ref{app:ccd_dcd}), the construction of the UCJ circuit by double factorization and its effect on momentum
conservation (Sec.~\ref{sec:ucj_df}), the qubit layout and the list of all hardware runs
(Secs.~\ref{app:layout} and \ref{app:hwruns}), the scan of the sampling and target parameters with exact sampling
(Sec.~\ref{app:landscape}), the support of UCJ states initialized with DCD amplitudes (Sec.~\ref{app:ccucj}), and the
signed error of the compact Hamiltonian (Sec.~\ref{app:signed}).

\vspace{0.5em}
\noindent\rule{\textwidth}{0.4pt}

\section{Transcorrelated Hubbard Hamiltonian in momentum space}
\label{sec:tc_derivation}

Here we give the full momentum-space form of the transcorrelated Hubbard Hamiltonian, which is
indicated in Eq.~\eqref{eq:tc_kspace} of the main text, and its derivation, following
Ref.~\cite{dobrautz2019hubbardtc} with the notation of the main text. The correlator
\(\hat\tau=J\sum_l n_{l\uparrow}n_{l\downarrow}\) commutes with the interaction, so only the hopping is
transformed. Since
\([a^\dagger_{i\sigma}a_{j\sigma},\hat\tau]=J\,a^\dagger_{i\sigma}a_{j\sigma}(n_{j\bar\sigma}-n_{i\bar\sigma})\)
and the densities commute with the hop, the nested commutators of the Baker--Campbell--Hausdorff
expansion sum up to
\begin{equation}
e^{-\hat\tau}a^\dagger_{i\sigma}a_{j\sigma}e^{\hat\tau}
=a^\dagger_{i\sigma}a_{j\sigma}\,e^{J(n_{j\bar\sigma}-n_{i\bar\sigma})}.
\label{eq:si_dressed_hop}
\end{equation}
With \(n^2=n\) for fermionic number operators,
\begin{equation}
e^{J(n_{j\bar\sigma}-n_{i\bar\sigma})}
=1+\left(e^{J}-1\right)n_{j\bar\sigma}+\left(e^{-J}-1\right)n_{i\bar\sigma}
-2\left(\cosh J-1\right)n_{i\bar\sigma}n_{j\bar\sigma},
\label{eq:si_exp_factor}
\end{equation}
and the transformed Hamiltonian becomes
\begin{equation}
\bar H(J)=\hat H-t\sum_{\langle ij\rangle,\sigma}a^\dagger_{i\sigma}a_{j\sigma}
\left[\left(e^{J}-1\right)n_{j\bar\sigma}+\left(e^{-J}-1\right)n_{i\bar\sigma}
-2\left(\cosh J-1\right)n_{i\bar\sigma}n_{j\bar\sigma}\right],
\label{eq:si_tc_realspace}
\end{equation}
where \(\langle ij\rangle\) runs over both orderings of each nearest-neighbor pair. The terms with
\(e^{\pm J}-1\) are opposite-spin two-body terms, and the last term is a three-body term, in which an
electron of spin \(\sigma\) hops between two sites that are both occupied by electrons of spin
\(\bar\sigma\).

With the Fourier transformation Eq.~\eqref{eq:fourier}, the three additional terms become
\begin{align}
-t\sum_{\langle ij\rangle,\sigma}a^\dagger_{i\sigma}a_{j\sigma}n_{j\bar\sigma}
&=\frac{1}{N_s}\sum_{\mathbf p,\mathbf q,\mathbf k,\sigma}\varepsilon_{\mathbf p-\mathbf k}\,
c^\dagger_{\mathbf p-\mathbf k,\sigma}c^\dagger_{\mathbf q+\mathbf k,\bar\sigma}c_{\mathbf q\bar\sigma}c_{\mathbf p\sigma},
\label{eq:si_A_term}\\
-t\sum_{\langle ij\rangle,\sigma}a^\dagger_{i\sigma}a_{j\sigma}n_{i\bar\sigma}
&=\frac{1}{N_s}\sum_{\mathbf p,\mathbf q,\mathbf k,\sigma}\varepsilon_{\mathbf p}\,
c^\dagger_{\mathbf p-\mathbf k,\sigma}c^\dagger_{\mathbf q+\mathbf k,\bar\sigma}c_{\mathbf q\bar\sigma}c_{\mathbf p\sigma},
\label{eq:si_B_term}\\
-t\sum_{\langle ij\rangle,\sigma}a^\dagger_{i\sigma}a_{j\sigma}n_{i\bar\sigma}n_{j\bar\sigma}
&=\frac{1}{N_s^2}\sum_{\mathbf p,\mathbf q,\mathbf s,\mathbf k,\mathbf k',\sigma}
\varepsilon_{\mathbf p-\mathbf k+\mathbf k'}\,
c^\dagger_{\mathbf p-\mathbf k,\sigma}c^\dagger_{\mathbf q+\mathbf k',\bar\sigma}
c^\dagger_{\mathbf s+\mathbf k-\mathbf k',\bar\sigma}c_{\mathbf s\bar\sigma}c_{\mathbf q\bar\sigma}c_{\mathbf p\sigma}.
\label{eq:si_three_body}
\end{align}
The sum over sites conserves the total momentum, and the sum over the hopping direction yields the
dispersion: of the created momentum \(\mathbf p-\mathbf k\) when the density sits on the site \(j\) from
which the electron hops, and of the annihilated momentum \(\mathbf p\) when it sits on the target site
\(i\). In Eq.~\eqref{eq:si_three_body}, normal ordering \(n_{i\bar\sigma}n_{j\bar\sigma}\) in momentum space
produces in addition a two-body term with the coefficient \(\sum_{\mathbf k}\varepsilon_{\mathbf k}=0\),
which vanishes. Together with Eq.~\eqref{eq:hubbard_kspace}, this gives
\begin{equation}
\begin{split}
\bar H(J)={}&\sum_{\mathbf k,\sigma}\varepsilon_{\mathbf k}\,n_{\mathbf k\sigma}
+\frac{1}{N_s}\sum_{\mathbf p,\mathbf q,\mathbf k,\sigma}\omega(J,\mathbf p,\mathbf k)\,
c^\dagger_{\mathbf p-\mathbf k,\sigma}c^\dagger_{\mathbf q+\mathbf k,\bar\sigma}c_{\mathbf q\bar\sigma}c_{\mathbf p\sigma}\\
&-\frac{2(\cosh J-1)}{N_s^2}\sum_{\mathbf p,\mathbf q,\mathbf s,\mathbf k,\mathbf k',\sigma}
\varepsilon_{\mathbf p-\mathbf k+\mathbf k'}\,
c^\dagger_{\mathbf p-\mathbf k,\sigma}c^\dagger_{\mathbf q+\mathbf k',\bar\sigma}
c^\dagger_{\mathbf s+\mathbf k-\mathbf k',\bar\sigma}c_{\mathbf s\bar\sigma}c_{\mathbf q\bar\sigma}c_{\mathbf p\sigma},
\end{split}
\label{eq:si_tc_kspace}
\end{equation}
\begin{equation}
\omega(J,\mathbf p,\mathbf k)=\frac{U}{2}+\left(e^{J}-1\right)\varepsilon_{\mathbf p-\mathbf k}
+\left(e^{-J}-1\right)\varepsilon_{\mathbf p}.
\label{eq:si_omega}
\end{equation}
The last term of Eq.~\eqref{eq:si_tc_kspace} is \(\hat H_3(J)\) of Eq.~\eqref{eq:tc_kspace}.
Equations~\eqref{eq:si_tc_kspace} and \eqref{eq:si_omega} are Eqs.~(19) and (20) of
Ref.~\cite{dobrautz2019hubbardtc}, with the hopping \(-t\) included in \(\varepsilon_{\mathbf k}\).

\section{xTC versus full transcorrelation in SQD}
\label{app:xtc}

\begin{figure*}[!htb]
{\centering
\includegraphics[width=\textwidth]{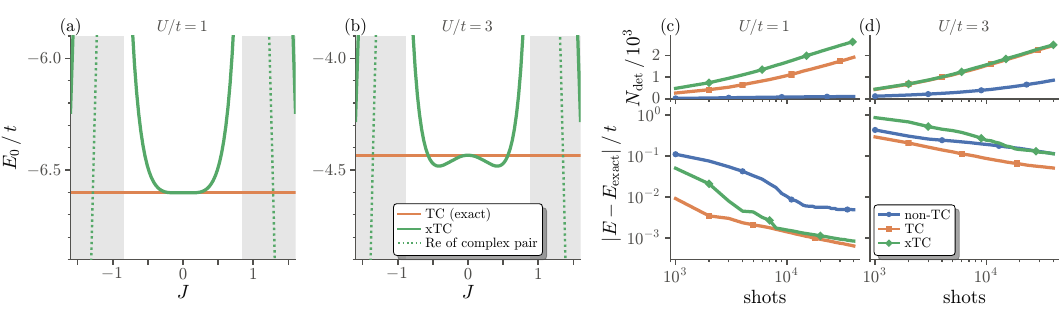}
\par}
\caption{xTC against exact transcorrelation at \(U/t=1\) and 3. (a,b)~Lowest eigenvalue of the exact transcorrelated (TC) and the xTC Hamiltonian against \(J\) for \(L=6\) in the \(K=0\) sector. In the grey regions the eigenvalue of the xTC Hamiltonian with the lowest real part is a complex pair, whose real part is shown dotted. (c,d)~SQD for \(L=10\) with UCJ circuits initialized with the DCD amplitudes of \(\hat{H}\) (non-TC), of \(\bar{H}(J=0.8)\) (TC) and of the xTC Hamiltonian at \(J=0.8\) (xTC). Upper panels: number of distinct \(K=0\) determinants. Lower panels: absolute error of the projected energy of \(\hat{H}\). Lines are means over five sampling runs.}
\label{fig:xtc}
\end{figure*}

The exact transcorrelated Hamiltonian contains three-body terms. In ab initio applications they are usually treated with the xTC approximation, which folds their normal-ordered contributions with respect to a reference into an effective two-body Hamiltonian~\cite{christlmaier2023xtc,liao2021tcPeriodicCC,liao2026isdf}. For atoms and molecules xTC is accurate~\cite{christlmaier2023xtc,schraivogel2023tccc2}, and it is the most common way to make transcorrelated methods affordable. For the Hubbard model with the Gutzwiller correlator this is not the case. Unlike the similarity transformation, the truncation changes the spectrum (Fig.~\ref{fig:xtc}(a,b)). At the compact parameter \(J_{\mathrm{proj}}\) the error of the xTC ground-state energy grows with the interaction, from \(4\times10^{-5}\,t\) at \(U/t=1\) to \(0.03\,t\) at \(U/t=3\) for \(L=6\), and at the larger \(J\) of the sampling source it reaches the order of \(t\). Beyond \(|J|\approx0.9\) the eigenvalue with the lowest real part is even a complex pair.

The approximation also affects the amplitudes of the sampling source. For \(L=10\), the xTC-DCD equations have no solution at \(J_{\mathrm{samp}}=1.0\): the continuation in \(J\) ends at a turning point near \(J=0.8\). We therefore compare the TC and xTC sources at \(J_{\mathrm{samp}}=0.8\), where the TC source gives nearly the same results as at 1.0, and diagonalize \(\hat{H}\) in both subspaces, so that only the sampled determinants differ (Fig.~\ref{fig:xtc}(c,d)). The xTC source finds as many or more distinct determinants than the TC source, but its errors are larger, by up to a factor of 1.3 at \(U/t=1\) and of 2 to 3 at \(U/t=3\), where it is no better than the non-TC source. The error is thus set by the quality of the sampled determinants, not by their number. For the Hubbard model, xTC is therefore not suited to generate the strongly transcorrelated sampling state of TC-SQD.

\section{CCD versus DCD amplitudes}
\label{app:ccd_dcd}

In SQD the circuit parameters are commonly taken from the doubles amplitudes of a CCSD calculation~\cite{robledomoreno2024sqd}. Coupled cluster, however, fails for Hubbard rings at intermediate and strong interaction~\cite{paldus1984polyene,piecuch1990polyene,bulik2015ccd0}. Kats and Manby suspected that truncated coupled cluster treats the exchange between clusters incompletely, and removed the corresponding terms from the quadratic part of the CCD equations, which gives the distinguishable cluster doubles (DCD) method~\cite{kats2013dcd}. For a stretched H\(_6\) ring they showed that DCD stays close to the exact energy, whereas coupled cluster with Brueckner orbitals deviates strongly from it~\cite{kats2013dcd}. We therefore initialize all circuits with DCD amplitudes, and compare here the two methods for the systems of this work.

\begin{figure*}[!htb]
{\centering
\includegraphics[width=\textwidth]{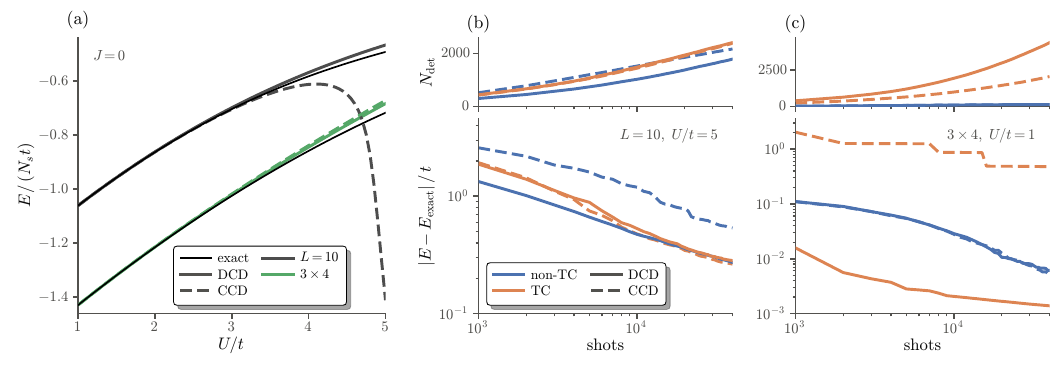}
\par}
\caption{(a)~Ground-state energy per site without transcorrelation against \(U/t\) for the 10-site ring (grey) and the \(3\times4\) lattice (green): exact (thin black), DCD (solid) and CCD (dashed). (b,c)~Noiseless sampling from UCJ circuits initialized with DCD (solid) or CCD (dashed) amplitudes, for the non-TC (blue) and the TC source at \(J_{\mathrm{samp}}=1.0\) (orange), (b)~for \(L=10\) at \(U/t=5\) and (c)~for the \(3\times4\) lattice at \(U/t=1\). Upper panels: number of distinct \(K=0\) determinants. Lower panels: absolute error of the projected energy of \(\hat{H}\). Lines are means over five sampling runs.}
\label{fig:ccd_dcd}
\end{figure*}

Figure~\ref{fig:ccd_dcd}(a) shows the ground-state energies of the 10-site ring and the \(3\times4\) lattice without transcorrelation. At weak interaction CCD and DCD agree with the exact energy. With increasing interaction the CCD energy of the ring falls below the exact one, and at strong interaction it even decreases with \(U\), whereas the exact energy increases. DCD stays slightly above the exact energy over the whole range, and for the \(3\times4\) lattice both methods stay above it.

Where CCD fails, the UCJ circuit built from its amplitudes fails as well (Fig.~\ref{fig:ccd_dcd}(b,c)). For the ring at \(U/t=5\), the circuit from the unphysical CCD solution without transcorrelation rarely returns the Hartree--Fock determinant, and the error of \(\hat{H}\) on its samples is about twice as large as with DCD amplitudes at every shot budget. For the \(3\times4\) lattice at \(U/t=1\), the TC-CCD amplitudes at \(J_{\mathrm{samp}}=1.0\) give a circuit that almost never returns the Hartree--Fock determinant and puts a large part of its weight outside the \(K=0\) sector. It finds about half as many distinct determinants as the TC-DCD circuit, and its error stays about two orders of magnitude larger. Where the two sets of amplitudes agree, as for the TC source of the ring and the non-TC source of the \(3\times4\) lattice, the two circuits give the same results.

\section{UCJ circuit from the doubles amplitudes}
\label{sec:ucj_df}

This section derives the UCJ circuit of the main text from the doubles amplitudes by double
factorization~\cite{motta2021lowrank,matsuzawa2020jastrow}, identifies the approximations that enter the circuit,
and analyses their effect on momentum conservation. All identities stated below were also checked numerically by
explicit construction of the operators in Fock space.

\subsection{Orbital rotations}

We use $N$ spatial orbitals, with the occupied orbitals $i,j$ and the virtual orbitals $a,b$ of the Hartree--Fock
determinant, and write
\begin{equation}
  \Gam{m} \;\equiv\; \sum_{pq} m_{pq}\, a\dg_p a_q
  \label{eq:gamma}
\end{equation}
for the one-body operator of an $N\times N$ matrix $m$. Spin labels are suppressed, and the spin-summed case follows
from $a\dg_a a_i \to \sum_\sigma a\dg_{a\sigma} a_{i\sigma}$. For a unitary matrix $U=e^{K}$ with anti-Hermitian $K$,
the operator $\Uop=\exp(\Gam{K})$ on Fock space acts on the orbital labels as~\cite{thouless1960}
\begin{equation}
  \Uop\, a\dg_r\, \Uop\dg = \sum_p U_{pr}\, a\dg_p ,
  \qquad
  \Uop\, \Gam{m}\, \Uop\dg = \Gam{U m U\dg},
  \label{eq:thouless}
\end{equation}
since commutation with $\Gam{K}$ multiplies the orbital label by $K$, and the nested commutators of the Hadamard
expansion sum up to $e^{K}$. On a quantum computer, $\Uop$ is realized exactly by a network of $N(N-1)/2$ Givens
rotations of depth $N$~\cite{clements2016}.

\subsection{Double factorization}

With the pair index $\mu=(i,a)$, $E_\mu \equiv a\dg_a a_i$ and $t_{\mu\nu}\equiv t_{ijab}$, the doubles operator reads
$T_2=\sum_{ijab}t_{ijab}\,(a\dg_a a_i)(a\dg_b a_j)=\sum_{\mu\nu}t_{\mu\nu}E_\mu E_\nu$, with a pair matrix $t$ that is
symmetric because $t_{ijab}=t_{jiba}$. Its spectral decomposition $t_{\mu\nu}=\sum_k\lambda_k v^{(k)}_\mu v^{(k)}_\nu$
gives
\begin{equation}
  T_2 = \sum_k \lambda_k M_k^2 ,
  \qquad
  M_k = \sum_{ia} v^{(k)}_{ia}\, a\dg_a a_i ,
  \label{eq:first}
\end{equation}
without approximation, since the coefficient separates in $\mu$ and $\nu$ and no commutation of the $E_\mu$ is needed.
The number of terms equals the rank of $t$. The one-body operators $M_k$ are not Hermitian, because their coefficient
matrices are confined to the virtual--occupied block. With $X=M+M\dg$, $Y=i(M-M\dg)$, $A=X+Y$ and $B=X-Y$, all
Hermitian, the polarization identity $\{X,Y\}=\tfrac12[(X{+}Y)^2-(X{-}Y)^2]$ gives
\begin{equation}
  M^2 - M^{\dagger 2} = -\frac{i}{2}\{X,Y\} = -\frac{i}{4}\big(A^2 - B^2\big),
  \qquad
  T_2 - T_2\dg = -\frac{i}{4}\sum_k \lambda_k\big(A_k^2 - B_k^2\big),
  \label{eq:sumsq}
\end{equation}
with two terms for each eigenvector of $t$, $2\nocc\nvir$ in total.

A Hermitian one-body operator $G=\Gam{g}$ with $g=W\operatorname{diag}(\xi)W\dg$ is, by Eq.~\eqref{eq:thouless}, a
rotated sum of number operators, and its square a rotated number--number operator,
\begin{equation}
  G = \mathcal{W}\Big(\sum_r \xi_r n_r\Big)\mathcal{W}\dg ,
  \qquad
  G^2 = \mathcal{W}\Big(\sum_{rs} Z_{rs}\, n_r n_s\Big)\mathcal{W}\dg ,
  \qquad Z = \xi\xi^{\!\top}.
  \label{eq:second}
\end{equation}
The operator $J=\sum_{rs}Z_{rs}n_rn_s$ is diagonal in the occupation-number basis, so that
$e^{iJ}=\prod_{rs}e^{\,iZ_{rs}n_rn_s}$ is a product of commuting controlled-phase gates, with single-qubit phases for
$r=s$ since $n_r^2=n_r$. Applying Eq.~\eqref{eq:second} to each $A_k$ and $B_k$ and labelling the $2\nocc\nvir$
terms by $\kappa$ gives the exact factorization
\begin{equation}
  T_2 - T_2\dg
  \;=\; \sum_{\kappa} \Uop_\kappa\, \big(i J_\kappa\big)\, \Uop_\kappa\dg ,
  \qquad
  J_\kappa = \sum_{pq} Z^{(\kappa)}_{pq}\, n_p n_q ,
  \label{eq:df}
\end{equation}
with $Z^{(\kappa)}=\mp(\lambda_k/4)\,\xi^{(\kappa)}(\xi^{(\kappa)})^{\!\top}$ for the $A$ and the $B$ terms. Since
$\Uop X^n\Uop\dg=(\Uop X\Uop\dg)^n$, also $\exp(\Uop_\kappa iJ_\kappa\Uop_\kappa\dg)=\Uop_\kappa e^{iJ_\kappa}\Uop_\kappa\dg$
holds exactly.

\subsection{Circuit and approximations}

The circuit replaces the exponential of the sum in Eq.~\eqref{eq:df} by the product
\begin{equation}
  \mathcal{A}_L = \prod_{\kappa=1}^{L}
  \Uop_\kappa\, e^{iJ_\kappa}\, \Uop_\kappa\dg ,
  \label{eq:ucj}
\end{equation}
which introduces up to three approximations. (i)~The product differs from the exponential of the sum by commutators of
the terms, starting with $\tfrac12[X_\kappa,X_{\kappa'}]$, since the rotations of different terms do not coincide.
(ii)~The terms are ordered by $|\lambda_k|$ and only the first $L$ of the $2\nocc\nvir$ terms are kept. Consecutive
rotations merge into one, so that $\mathcal{A}_L$ needs $L$ Givens networks. (iii)~In the LUCJ circuit, the
controlled-phase gates are restricted to a set $S$ of qubit pairs that the device connects,
\begin{equation}
  Z^{(\kappa)}_{pq} = 0 \quad \text{for } (p,q)\notin S, \quad \forall \kappa,
  \label{eq:mask}
\end{equation}
and the remaining entries are fitted to the amplitudes by minimizing $\lVert t^{\mathrm{rec}} - t\rVert^2$, with
\begin{equation}
  t^{\mathrm{rec}}_{ijab}
  = i \sum_\kappa \sum_{pq} Z^{(\kappa)}_{pq}\,
    U^{(\kappa)}_{ap}\overline{U^{(\kappa)}_{ip}}\,
    U^{(\kappa)}_{bq}\overline{U^{(\kappa)}_{jq}} .
  \label{eq:t2rec}
\end{equation}
In the hardware runs of this work, $S$ contains the opposite-spin pairs \((p,p)\) of the \(\alpha\) and \(\beta\)
chains and the diagonal same-spin terms, which are single-qubit phases.

\subsection{Momentum conservation}
\label{sec:momentum}

In the momentum basis the orbitals carry lattice momenta $k_p$, and the total momentum $K=\sum_{p\,\mathrm{occ}}k_p$ is
conserved by the Hamiltonian. With the momentum transfer $q_\mu=k_a-k_i$ of a pair index, momentum conservation of the
amplitudes, $k_i+k_j=k_a+k_b$, means that $t$ couples the transfer $q$ only with $-q$. For $q\neq-q$ the corresponding
block,
\begin{equation}
  t\big|_{\{q,-q\}} = \begin{pmatrix} 0 & T \\ T^{\!\top} & 0\end{pmatrix},
\end{equation}
has eigenvalues in pairs $\pm s_i$ with eigenvectors $(u_i,\pm v_i)/\sqrt2$ built from the singular vectors of $T$,
while the self-conjugate transfers $q=0$ and $q=L/2$ give single eigenvalues. With $M_\pm=(M_u\pm M_v)/\sqrt2$, where
$M_u$ carries the transfer $+q$ and $M_v$ the transfer $-q$,
\begin{equation}
  M_\pm^2 = \tfrac12\Big(
    \underbrace{M_u^2}_{+2q} \pm \underbrace{\{M_u,M_v\}}_{0}
    + \underbrace{M_v^2}_{-2q}\Big),
  \qquad
  s M_+^2 + (-s) M_-^2 = s\{M_u,M_v\}.
  \label{eq:cancel}
\end{equation}
Each square changes the momentum by $\pm2q$, but these parts cancel between the two members of a pair, so that
$T_2-T_2\dg$ and its exponential conserve momentum. Writing the generators of a pair as $X_\pm=s(\pm P+Q)$, with a
momentum-breaking part $P$ and a conserving part $Q$, the exact sum $X_++X_-\propto Q$ conserves momentum, the product
of Eq.~\eqref{eq:ucj} breaks it in second order through $\tfrac12[X_+,X_-]\propto s^2[P,Q]$, and keeping only one member
of a pair breaks it in first order, $X_+\propto s(P+Q)$. Since the two members of a pair have the same $|\lambda|$, a
truncation at a pair boundary keeps the cancellation. The fit of the LUCJ circuit treats the two terms of a pair
separately and can break the cancellation in first order.

In the momentum basis the translation operator is diagonal in the determinant basis, and so is the projector onto a
momentum sector. Momentum is therefore restored by keeping only the sampled determinants with $K=0$, as done in the
main text.

\section{Qubit layout on the quantum processor}
\label{app:layout}

\begin{figure*}[!htb]
{\centering
\includegraphics[width=\textwidth]{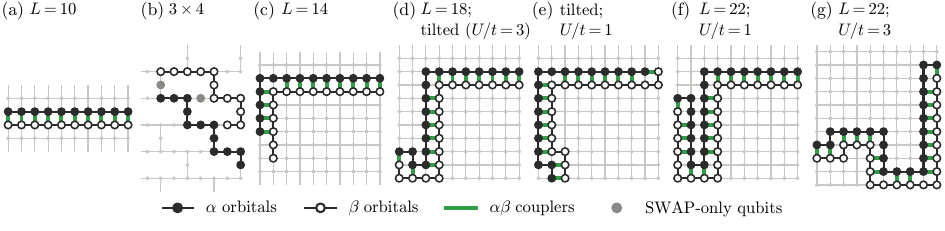}
\par}
\caption{Qubit layouts of the hardware runs of Figs.~\ref{fig:hardware} and \ref{fig:hw_bars} on \texttt{ibm\_chicago} (square lattice) and, in (b), on \texttt{ibm\_boston} (heavy-hex lattice): (a)~\(L=10\), (b)~\(3\times4\), (c)~\(L=14\), (d)~\(L=18\) and the tilted 18-site cluster at \(U/t=3\), which ran on the same qubits, (e)~the tilted cluster at \(U/t=1\), (f)~\(L=22\) at \(U/t=1\), and (g)~\(L=22\) at \(U/t=3\) on \texttt{ibm\_phoenix} (square lattice). Filled and open circles: qubits of the \(\alpha\) and \(\beta\) orbitals, connected along their chains. Green: couplers between the chains that carry the opposite-spin Jastrow terms. Grey dots in (b): qubits used only for SWAP gates.}
\label{fig:layout}
\end{figure*}

Figure~\ref{fig:layout} shows the qubit layouts of the hardware runs of Figs.~\ref{fig:hardware} and \ref{fig:hw_bars}. The \(\alpha\) and \(\beta\) orbitals occupy two chains of qubits, so that the orbital rotations act along each chain, and the couplers between the two chains carry the opposite-spin Jastrow terms. On \texttt{ibm\_chicago}, an IBM Nighthawk processor with its qubits on a square lattice, the \(L=10\) run uses a fixed orbital order with all 10 pairs on direct couplers. For the later runs the orbital order was left free and chosen, together with the placement on the device, for the largest estimated success probability on the calibration of the day. Then 12 of the 14 pairs (\(L=14\)), 15 of the 18 pairs (\(L=18\) and the tilted cluster) and 18 of the 22 pairs (\(L=22\)) lie on direct couplers, and the remaining pairs are brought together by fermionic SWAP gates. The \(L=22\) run at \(U/t=3\) used the same procedure on \texttt{ibm\_phoenix}, another Nighthawk processor, with 17 of the 22 pairs on direct couplers. On the heavy-hex lattice of \texttt{ibm\_boston}, no pair of the \(3\times4\) layout lies on a direct coupler, and all pairs are brought together by SWAP gates.

\section{Hardware runs}
\label{app:hwruns}

Table~\ref{tab:hwruns} lists the hardware runs shown in Figs.~\ref{fig:hardware} and \ref{fig:hw_bars}. Each run sampled the non-TC and the TC circuit of one system at one interaction strength. Budgets up to the largest single-run budget come from independent runs, and the larger budgets from pooling the shots of these runs.

\begin{table*}[htbp]
\caption{IBM hardware runs shown in Figs.~\ref{fig:hardware} and \ref{fig:hw_bars} (devices \texttt{ibm\_chicago}, \texttt{ibm\_boston} and \texttt{ibm\_phoenix}, dates in December 2026). For each run, the device, the date, the interaction strength, the sampling parameter \(J_{\mathrm{samp}}\) of the TC source, the LUCJ fit (ffsim regularization \(10^{-3}\) or quadratic penalty \(10^{-2}\) on the Jastrow matrix), the number of independent runs with their shot budgets, the largest budget of the pooled samples, and the error per CZ gate, estimated from the measured probability of the Hartree--Fock determinant relative to its noiseless value and to the readout of a circuit that prepares only the Hartree--Fock determinant, for the non-TC / TC circuit.}
\label{tab:hwruns}
\centering
\footnotesize
\setlength{\tabcolsep}{4pt}
\begin{tabular}{lccclllc}
\toprule
System & Device, date & \(U/t\) & \(J_{\mathrm{samp}}\) & Fit & Runs \(\times\) shots & Largest pooled & Error per CZ (\%) \\
\midrule
$L=10$ & chicago, 12-03 & 1 & 1.0 & reg.\ $10^{-3}$ & 5 $\times$ ($2\times10^{3}$--$2\times10^{4}$) & $10^{5}$ & 0.38 / 0.38 \\
$L=10$ & chicago, 12-03 & 3 & 1.0 & reg.\ $10^{-3}$ & 5 $\times$ ($2\times10^{3}$--$2\times10^{4}$) & $10^{5}$ & 0.40 / 0.33 \\
$3\times4$ & boston, 12-04 & 1 & 1.0 & reg.\ $10^{-3}$ & 5 $\times$ ($10^{4}$--$10^{5}$) & $5\times10^{5}$ & 0.37 / 0.38 \\
$3\times4$ & boston, 12-04 & 3 & 1.0 & reg.\ $10^{-3}$ & 5 $\times$ ($10^{4}$--$10^{5}$) & $5\times10^{5}$ & 0.37 / 0.39 \\
$L=14$ & chicago, 12-10 & 1 & 1.0 & pen.\ $10^{-2}$ & 5 $\times$ ($10^{4}$--$10^{5}$) & $5\times10^{5}$ & 0.49 / 0.48 \\
$L=14$ & chicago, 12-10 & 3 & 1.0 & pen.\ $10^{-2}$ & 5 $\times$ ($10^{4}$--$10^{5}$) & $5\times10^{5}$ & 0.48 / 0.47 \\
$L=18$ & chicago, 12-11 & 1 & 0.9 & pen.\ $10^{-2}$ & 5 $\times$ ($5\times10^{4}$--$5\times10^{5}$) & $2.5\times10^{6}$ & 0.45 / 0.42 \\
$L=18$ & chicago, 12-11 & 3 & 0.975 & pen.\ $10^{-2}$ & 5 $\times$ ($5\times10^{4}$--$5\times10^{5}$) & $2.5\times10^{6}$ & 0.45 / 0.43 \\
tilted 18 & chicago, 12-12 & 1 & 1.0 & pen.\ $10^{-2}$ & 1 $\times$ ($5\times10^{4}$--$5\times10^{5}$) & -- & 0.40 / 0.41 \\
tilted 18 & chicago, 12-14 & 3 & 1.0 & pen.\ $10^{-2}$ & 20 $\times$ ($5\times10^{4}$--$5\times10^{5}$) & $10^{7}$ & 0.61 / 0.61 \\
$L=22$ & chicago, 12-10 & 1 & 0.8375 & pen.\ $10^{-2}$ & 5 $\times$ ($10^{5}$--$10^{6}$) & $5\times10^{6}$ & 0.43 / 0.45 \\
$L=22$ & phoenix, 12-21 & 3 & 0.9125 & pen.\ $10^{-2}$ & 5 $\times$ ($5\times10^{4}$--$5\times10^{5}$) & $2.5\times10^{6}$ & 0.44 / 0.43 \\
\bottomrule
\end{tabular}
\end{table*}

\section{Exact source-target scan for the ideal sampling distribution}
\label{app:landscape}
We scan \(J_{\mathrm{samp}}\) and \(J_{\mathrm{proj}}\) independently with an ideal source: determinants are drawn from the exact right ground state of \(\bar{H}(J_{\mathrm{samp}})\), and the resulting subspace is diagonalized with \(\bar{H}(J_{\mathrm{proj}})\). The scan is done for \(L=6\) with 96 sampling trials per grid point, since it needs an exact diagonalization at every point.

\begin{figure*}[!t]
{\centering
\includegraphics[width=0.8\textwidth]{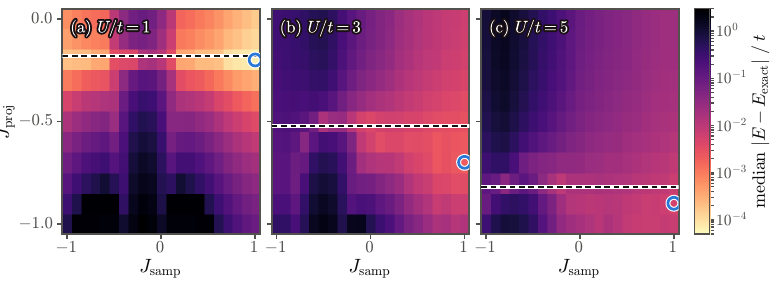}
\par}
\caption{Median absolute error of the projected ground-state energy over the plane \((J_{\mathrm{samp}},J_{\mathrm{proj}})\) for exact sampling with \(10^3\) shots at \(L=6\), for \(U/t=1\) (a), \(3\) (b) and \(5\) (c), over 96 trials per grid point. The dashed line marks \(J_{\mathrm{proj}}\) of Eq.~\eqref{eq:Jopt_HF} and the circle the best pair on the grid. Since \(\pm J_{\mathrm{proj}}\) give identical projected energies, only \(J_{\mathrm{proj}}\le0\) is shown.}
\label{fig:landscape}
\end{figure*}

Figure~\ref{fig:landscape} shows the error at \(10^3\) shots. In all three cases the best pair lies at \(J_{\mathrm{samp}}=1.0\), the largest value of the grid, and at a target close to \(J_{\mathrm{proj}}\): at \(-0.2\) against \(-0.18\) for \(U/t=1\), and at somewhat larger magnitudes, \(-0.7\) and \(-0.9\) against \(-0.52\) and \(-0.82\), for \(U/t=3\) and 5.

\section{CC-initialized UCJ statevectors in practice}
\label{app:ccucj}

Section~\ref{app:landscape} shows what can be reached when determinants are drawn from the exact ground state. Here we replace this source by the UCJ state initialized with DCD amplitudes, and keep the sampling protocol, shot budgets and number of trials.

\begin{figure*}[!t]
{\centering
\includegraphics[width=\textwidth]{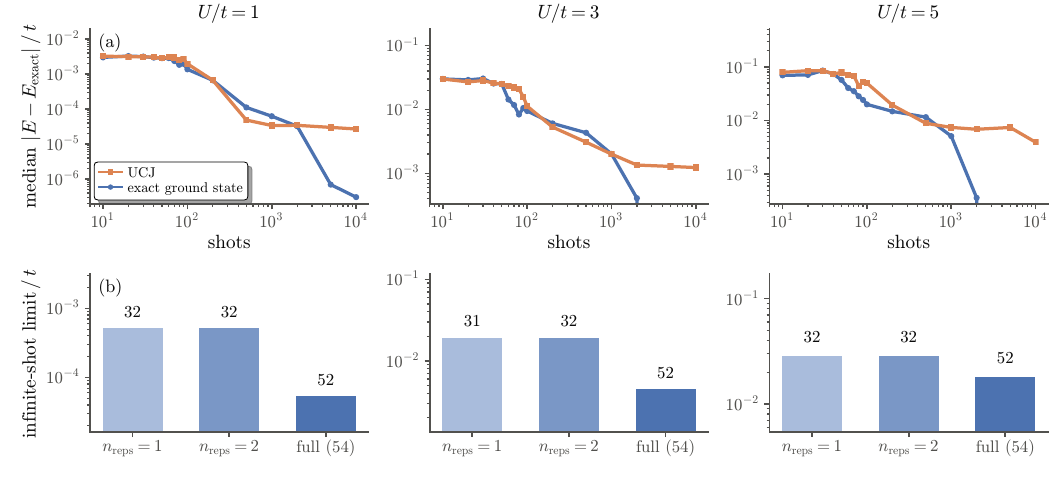}
\par}
\caption{UCJ statevectors initialized with DCD amplitudes for \(L=6\), with \(U/t=1\), \(3\) and \(5\) from left to right. (a)~Median absolute error of the projected energy against the number of shots, for sampling from the UCJ state and from the exact ground state, each at its best pair \((J_{\mathrm{samp}},|J_{\mathrm{proj}}|)\). Medians are over 96 trials. (b)~Error limit for infinitely many shots, obtained from all \(K=0\) determinants that carry weight in the UCJ state, for \(n_{\mathrm{reps}}=1\), \(2\) and the full factorization (54 terms). The number above each bar is the number of these determinants, out of 52 with even excitation rank and 68 in total.}
\label{fig:ccucj}
\end{figure*}

At small shot budgets both sources give nearly the same error, but the UCJ curve flattens while the error of exact sampling keeps falling (Fig.~\ref{fig:ccucj}(a)). After about a thousand shots the UCJ has found almost all determinants it can reach.

The reason is the support of the UCJ state (Fig.~\ref{fig:ccucj}(b)). In the momentum basis the singles amplitudes vanish, and a UCJ built from doubles alone preserves the excitation parity of the Hartree--Fock determinant. Only the 52 of the 68 \(K=0\) determinants with even excitation rank carry weight. Truncating the factorization to \(n_{\mathrm{reps}}=1\) or \(2\) reduces the support to 32 determinants and raises the infinite-shot error by a factor of 10 at \(U/t=1\), 4 at \(U/t=3\) and 1.6 at \(U/t=5\).

The full factorization does not conserve momentum exactly, so some shots fall outside \(K=0\) and are discarded. This fraction is smallest near \(J_{\mathrm{proj}}\) and grows to at most \(0.4\%\) at \(J_{\mathrm{samp}}=1.0\). The truncated UCJ conserves momentum to machine precision.

\begin{figure*}[!t]
{\centering
\includegraphics[width=\textwidth]{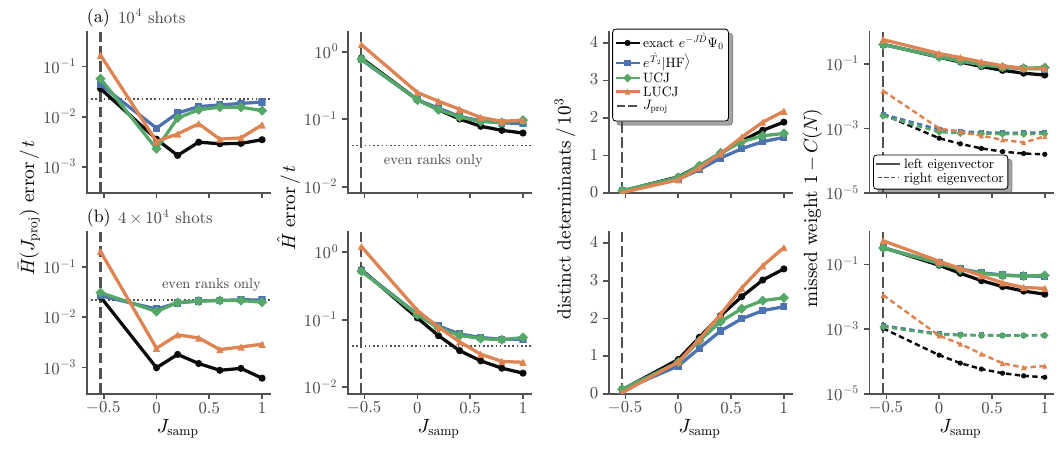}
\par}
\caption{Sample-based diagonalization of the \(L=10\) ring at \(U/t=3\) against the sampling parameter \(J_{\mathrm{samp}}\), for (a) \(10^{4}\) and (b) \(4\times10^{4}\) shots. The determinants are sampled from the exact right ground state of \(\bar{H}(J_{\mathrm{samp}})\), from the coupled-cluster state \(e^{\hat{T}_2}|\Phi_{\mathrm{HF}}\rangle\) with TC-DCD amplitudes, from the UCJ circuit with all factorization terms and from the one-layer LUCJ circuit used on hardware. The columns show the errors of \(\bar{H}(J_{\mathrm{proj}})\) and \(\hat{H}\), the number of distinct determinants and the weight of the left (solid) and right (dashed) eigenvector of \(\bar{H}(J_{\mathrm{proj}})\) that the sampled determinants miss. The dotted lines give the errors on all \(K=0\) determinants of even excitation rank, the largest space that \(e^{\hat{T}_2}|\Phi_{\mathrm{HF}}\rangle\) and the UCJ circuit can reach. The dashed vertical line marks \(J_{\mathrm{proj}}\). All values are means over five runs.}
\label{fig:ucj_vs_exact}
\end{figure*}

Figure~\ref{fig:ucj_vs_exact} locates where the advantage of the TC source is lost at \(U/t=3\), for \(L=10\). At each \(J_{\mathrm{samp}}\) we sample from four states: the exact right ground state of \(\bar{H}(J_{\mathrm{samp}})\), the coupled-cluster state \(e^{\hat{T}_2}|\Phi_{\mathrm{HF}}\rangle\) with the TC-DCD amplitudes, the full UCJ and the one-layer LUCJ circuit used on hardware. With exact sampling the error of \(\hat{H}\) keeps falling with \(J_{\mathrm{samp}}\), and that of \(\bar{H}(J_{\mathrm{proj}})\) stays well below the even-rank value for all \(J_{\mathrm{samp}}\ge0\). The coupled-cluster state and the full UCJ approach the error obtained with all \(K=0\) determinants of even excitation rank (dotted), so the loss comes from the restriction to even excitation ranks, which the coupled-cluster state already has, and not from the circuit.

\section{Absence of a variational bound for the compact target}
\label{app:signed}

\begin{figure*}[!t]
{\centering
\includegraphics[width=\textwidth]{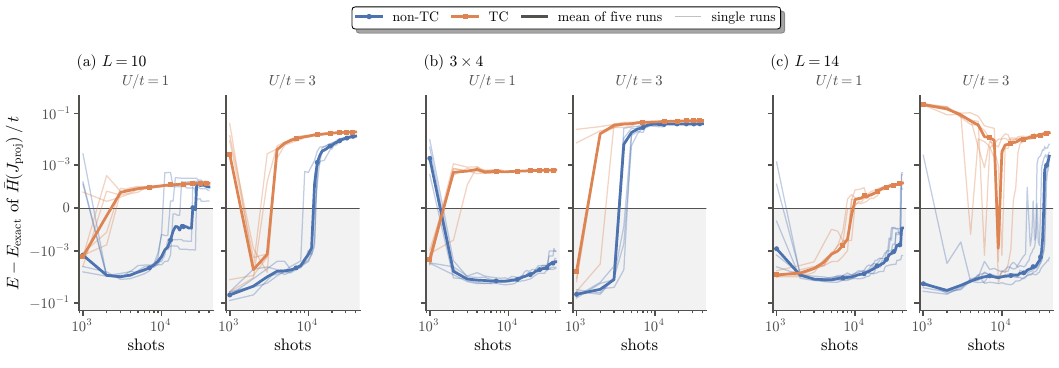}
\par}
\caption{Signed error \(E-E_{\mathrm{exact}}\) of the projected energy of \(\bar{H}(J_{\mathrm{proj}})\) for the noiseless UCJ samples of Fig.~\ref{fig:noiseless_circuits}, for (a)~\(L=10\), (b)~the \(3\times4\) lattice and (c)~\(L=14\) at \(U/t=1\) and 3, with the non-TC (blue) and the TC (orange) source. Thin lines: single runs; thick lines: mean of five runs. The vertical axis is linear within \(\pm10^{-4}\,t\) and logarithmic outside, and the grey area marks energies below the exact one.}
\label{fig:signed}
\end{figure*}

Since \(\bar{H}(J_{\mathrm{proj}})\) is not Hermitian, its projected eigenvalue is not an upper bound to the exact energy. Figure~\ref{fig:signed} shows the signed error for the noiseless UCJ samples of Fig.~\ref{fig:noiseless_circuits}. With the non-TC source, which finds few determinants, the energy lies below the exact one over most of the shot range, by up to a few \(10^{-2}\,t\). With the TC source this happens mainly at the smallest budgets, in 6\% of the single-run points against 59\% for the non-TC source. The undershoot is thus a property of small subspaces and shrinks as the subspace grows.

\ifdefined\SIinmain\else
\bibliographystyle{unsrt}
\bibliography{references}

@article{Nogaki2026,
  author  = {Nogaki, Kosuke and Backes, Steffen and Shirakawa, Tomonori and Yunoki, Seiji and Arita, Ryotaro},
  title   = {Symmetry-adapted energy estimation on quantum devices},
  journal = {Physical Review B},
  volume  = {114},
  number  = {6},
  pages   = {065124},
  year    = {2026},
  doi     = {10.1103/w3bj-r494}
}

@article{hubbard1963,
  author  = {Hubbard, J.},
  title   = {Electron correlations in narrow energy bands},
  journal = {Proceedings of the Royal Society of London. Series A. Mathematical and Physical Sciences},
  volume  = {276},
  number  = {1365},
  pages   = {238--257},
  year    = {1963},
  doi     = {10.1098/rspa.1963.0204}
}

@article{gutzwiller1963,
  author  = {Gutzwiller, Martin C.},
  title   = {Effect of Correlation on the Ferromagnetism of Transition Metals},
  journal = {Physical Review Letters},
  volume  = {10},
  pages   = {159--162},
  year    = {1963},
  doi     = {10.1103/PhysRevLett.10.159}
}

@article{gutzwiller1965,
  author  = {Gutzwiller, Martin C.},
  title   = {Correlation of Electrons in a Narrow $s$ Band},
  journal = {Physical Review},
  volume  = {137},
  number  = {6A},
  pages   = {A1726--A1735},
  year    = {1965},
  doi     = {10.1103/PhysRev.137.A1726}
}

@article{boys1969transcorrelated,
  author  = {Boys, S. F. and Handy, N. C.},
  title   = {The determination of energies and wavefunctions with full electronic correlation},
  journal = {Proceedings of the Royal Society of London. Series A. Mathematical and Physical Sciences},
  volume  = {310},
  number  = {1500},
  pages   = {43--61},
  year    = {1969},
  doi     = {10.1098/rspa.1969.0061}
}

@article{dobrautz2019hubbardtc,
  author  = {Dobrautz, Werner and Luo, Hongjun and Alavi, Ali},
  title   = {Compact numerical solutions to the two-dimensional repulsive {Hubbard} model obtained via nonunitary similarity transformations},
  journal = {Physical Review B},
  volume  = {99},
  pages   = {075119},
  year    = {2019},
  doi     = {10.1103/PhysRevB.99.075119}
}

@article{sokolov2023exacttc,
  author  = {Sokolov, Igor O. and Dobrautz, Werner and Luo, Hongjun and Alavi, Ali and Tavernelli, Ivano},
  title   = {Orders of magnitude increased accuracy for quantum many-body problems on quantum computers via an exact transcorrelated method},
  journal = {Physical Review Research},
  volume  = {5},
  pages   = {023174},
  year    = {2023},
  doi     = {10.1103/PhysRevResearch.5.023174}
}

@article{dobrautz2024tchardware,
  author  = {Dobrautz, Werner and Sokolov, Igor O. and Liao, Ke and L{\'o}pez R{\'i}os, Pablo and Rahm, Martin and Alavi, Ali and Tavernelli, Ivano},
  title   = {Toward Real Chemical Accuracy on Current Quantum Hardware Through the Transcorrelated Method},
  journal = {Journal of Chemical Theory and Computation},
  volume  = {20},
  number  = {10},
  pages   = {4146--4160},
  year    = {2024},
  doi     = {10.1021/acs.jctc.4c00070}
}

@article{christlmaier2023xtc,
  author  = {Christlmaier, Evelin Martine Corvid and Schraivogel, Thomas and L{\'o}pez R{\'i}os, Pablo and Alavi, Ali and Kats, Daniel},
  title   = {{xTC}: An efficient treatment of three-body interactions in transcorrelated methods},
  journal = {The Journal of Chemical Physics},
  volume  = {159},
  number  = {1},
  pages   = {014113},
  year    = {2023},
  doi     = {10.1063/5.0154445}
}

@article{schraivogel2021tcccsd,
  author  = {Schraivogel, Thomas and Cohen, Aron J. and Alavi, Ali and Kats, Daniel},
  title   = {Transcorrelated coupled cluster methods},
  journal = {The Journal of Chemical Physics},
  volume  = {155},
  pages   = {191101},
  year    = {2021},
  doi     = {10.1063/5.0072495}
}

@article{preskill2018nisq,
  author  = {Preskill, John},
  title   = {Quantum Computing in the {NISQ} era and beyond},
  journal = {Quantum},
  volume  = {2},
  pages   = {79},
  year    = {2018},
  doi     = {10.22331/q-2018-08-06-79}
}

@article{purvis1982ccsd,
  author  = {Purvis, George D. and Bartlett, Rodney J.},
  title   = {A full coupled-cluster singles and doubles model: The inclusion of disconnected triples},
  journal = {The Journal of Chemical Physics},
  volume  = {76},
  number  = {4},
  pages   = {1910--1918},
  year    = {1982},
  doi     = {10.1063/1.443164}
}

@article{werner2020molpro,
  author  = {Werner, Hans-Joachim and Knowles, Peter J. and Manby, Frederick R. and Black, Joshua A. and Doll, Klaus and He{\ss}elmann, Andreas and Kats, Daniel and K{\"o}hn, Andreas and Korona, Tatiana and Kreplin, David A. and Ma, Qianli and Miller, Thomas F. and Mitrushchenkov, Alexander and Peterson, Kirk A. and Polyak, Iakov and Rauhut, Guntram and Sibaev, Marat},
  title   = {The {Molpro} quantum chemistry package},
  journal = {The Journal of Chemical Physics},
  volume  = {152},
  number  = {14},
  pages   = {144107},
  year    = {2020},
  doi     = {10.1063/5.0005081}
}

@article{motta2023lucj,
  author  = {Motta, Mario and Sung, Kevin J. and Whaley, K. Birgitta and Head-Gordon, Martin and Shee, James},
  title   = {Bridging physical intuition and hardware efficiency for correlated electronic states: the local unitary cluster {Jastrow} ansatz for electronic structure},
  journal = {Chemical Science},
  volume  = {14},
  number  = {40},
  pages   = {11213--11227},
  year    = {2023},
  doi     = {10.1039/D3SC02516K}
}

@article{robledomoreno2024sqd,
  author        = {Robledo-Moreno, Javier and Motta, Mario and Haas, Holger and Javadi-Abhari, Ali and Jurcevic, Petar and Kirby, William and Martiel, Simon and Sharma, Kunal and Sharma, Sandeep and Shirakawa, Tomonori and Sitdikov, Iskandar and Sun, Rong-Yang and Sung, Kevin J. and Takita, Maika and Tran, Minh C. and Yunoki, Seiji and Mezzacapo, Antonio},
  title         = {Chemistry beyond the scale of exact diagonalization on a quantum-centric supercomputer},
  journal       = {Science Advances},
  volume        = {11},
  number        = {25},
  pages         = {eadu9991},
  year          = {2025},
  doi           = {10.1126/sciadv.adu9991},
  eprint        = {2405.05068},
  archivePrefix = {arXiv}
}

@article{kanno2023qsci,
  author        = {Kanno, Keita and Kohda, Masaya and Imai, Ryosuke and Koh, Sho and Mitarai, Kosuke and Mizukami, Wataru and Nakagawa, Yuya O.},
  title         = {Quantum-selected configuration interaction: {C}lassical diagonalization of {H}amiltonians in subspaces selected by quantum computers},
  journal       = {Physical Review Research},
  volume        = {8},
  number        = {2},
  pages         = {023268},
  year          = {2026},
  doi           = {10.1103/dmn4-snfx},
  eprint        = {2302.11320},
  archivePrefix = {arXiv}
}

@article{motta2024subspace,
  author  = {Motta, Mario and Kirby, William and Liepuoniute, Ieva and Sung, Kevin J. and Cohn, Jeffrey and Mezzacapo, Antonio and Klymko, Katherine and Nguyen, Nam and Yoshioka, Nobuyuki and Rice, Julia E.},
  title   = {Subspace methods for electronic structure simulations on quantum computers},
  journal = {Electronic Structure},
  volume  = {6},
  number  = {1},
  pages   = {013001},
  year    = {2024},
  doi     = {10.1088/2516-1075/ad3592}
}

@article{liao2021tcPeriodicCC,
  author  = {Liao, Ke and Schraivogel, Thomas and Luo, Hongjun and Kats, Daniel and Alavi, Ali},
  title   = {Towards efficient and accurate ab initio solutions to periodic systems via transcorrelation and coupled cluster theory},
  journal = {Physical Review Research},
  volume  = {3},
  pages   = {033072},
  year    = {2021},
  doi     = {10.1103/PhysRevResearch.3.033072}
}

@article{filip2025deterministicJastrow,
  author  = {Filip, Maria-Andreea and Christlmaier, Evelin Martine Corvid and Haupt, J. Philip and Kats, Daniel and L{\'o}pez R{\'i}os, Pablo and Alavi, Ali},
  title   = {Deterministic optimization of Jastrow factors},
  journal = {The Journal of Chemical Physics},
  volume  = {163},
  pages   = {084107},
  year    = {2025},
  doi     = {10.1063/5.0284106}
}

@article{mikkelsen2025qsciTimeEvolved,
  author  = {Mikkelsen, Mathias and Nakagawa, Yuya O.},
  title   = {Quantum-selected configuration interaction with time-evolved state},
  journal = {Physical Review Research},
  number  = {4},
  volume  = {7},
  pages   = {043043},
  year    = {2025},
  doi     = {10.1103/75pv-hbrx}
}

@article{ammar2023tcSCI,
  author  = {Ammar, Abdallah and Scemama, Anthony and Giner, Emmanuel},
  title   = {Transcorrelated selected configuration interaction in a bi-orthonormal basis and with a cheap three-body correlation factor},
  journal = {The Journal of Chemical Physics},
  volume  = {159},
  pages   = {114121},
  year    = {2023},
  doi     = {10.1063/5.0163831}
}

@article{ammar2024compactificationTC,
  author  = {Ammar, Abdallah and Scemama, Anthony and Loos, Pierre-Fran{\c c}ois and Giner, Emmanuel},
  title   = {Compactification of determinant expansions via transcorrelation},
  journal = {The Journal of Chemical Physics},
  volume  = {161},
  pages   = {084104},
  year    = {2024},
  doi     = {10.1063/5.0217650}
}

@misc{kats2026elemco,
  author        = {Kats, Daniel and Rickert, Charlotte and Schraivogel, Thomas and Simula, Kristoffer and Usvyat, Denis and Wu, Fangcheng},
  title         = {{ElemCo.jl}: A {Julia} package for electron-correlation methods},
  year          = {2026},
  eprint        = {2608.27177},
  archivePrefix = {arXiv},
  primaryClass  = {physics.chem-ph}
}

@article{reinholdt2025qscilimits,
  author  = {Reinholdt, Peter and Ziems, Karl Michael and Kjellgren, Erik Rosendahl and Coriani, Sonia and Sauer, Stephan P. A. and Kongsted, Jacob},
  title   = {Critical Limitations in Quantum-Selected Configuration Interaction Methods},
  journal = {Journal of Chemical Theory and Computation},
  volume  = {21},
  number  = {14},
  pages   = {6811--6822},
  year    = {2025},
  doi     = {10.1021/acs.jctc.5c00375}
}

@misc{vaquerosabater2026qsci,
  author        = {Vaquero-Sabater, Nonia and Carreras, Abel and Broers, Lukas and Shirakawa, Tomonori and Yunoki, Seiji and Casanova, David},
  title         = {Noise and Configuration Recovery Impact on Quantum Selected Configuration Interaction},
  year          = {2026},
  eprint        = {2605.23697},
  archivePrefix = {arXiv},
  primaryClass  = {quant-ph}
}

@misc{fujimoto2026hf,
  author        = {Fujimoto, Ayaka and Matsumoto, Norifumi and Kanasugi, Shota and Maruyama, Kazunori and Oshima, Hirotaka},
  title         = {Circuit growth and subspace read-out in quantum-selected configuration interaction: {S}eparating the {Hartree-Fock} determinant},
  year          = {2026},
  eprint        = {2610.03114},
  archivePrefix = {arXiv},
  primaryClass  = {quant-ph}
}

@article{wahlenstrothman2015,
  author  = {Wahlen-Strothman, Jacob M. and Jim{\'e}nez-Hoyos, Carlos A. and Henderson, Thomas M. and Scuseria, Gustavo E.},
  title   = {{Lie} algebraic similarity transformed {H}amiltonians for lattice model systems},
  journal = {Physical Review B},
  volume  = {91},
  number  = {4},
  pages   = {041114},
  year    = {2015},
  doi     = {10.1103/physrevb.91.041114}
}

@article{baiardi2020tcdmrg,
  author  = {Baiardi, Alberto and Reiher, Markus},
  title   = {Transcorrelated density matrix renormalization group},
  journal = {The Journal of Chemical Physics},
  volume  = {153},
  number  = {16},
  pages   = {164115},
  year    = {2020},
  doi     = {10.1063/5.0028608}
}

@article{corbett2025tcdmrg,
  author  = {Corbett, Benjamin and Miyake, Akimasa},
  title   = {Scaling up the transcorrelated density matrix renormalization group},
  journal = {Physical Review B},
  volume  = {112},
  number  = {16},
  pages   = {165120},
  year    = {2025},
  doi     = {10.1103/nzrt-l2j1}
}

@misc{mcardle2020tcqc,
  author        = {McArdle, Sam and Tew, David P.},
  title         = {Improving the accuracy of quantum computational chemistry using the transcorrelated method},
  year          = {2020},
  eprint        = {2006.11181},
  archivePrefix = {arXiv},
  primaryClass  = {quant-ph}
}

@article{motta2020tcqc,
  author  = {Motta, Mario and Gujarati, Tanvi P. and Rice, Julia E. and Kumar, Ashutosh and Masteran, Conner and Latone, Joseph A. and Lee, Eunseok and Valeev, Edward F. and Takeshita, Tyler Y.},
  title   = {Quantum simulation of electronic structure with a transcorrelated {H}amiltonian: improved accuracy with a smaller footprint on the quantum computer},
  journal = {Physical Chemistry Chemical Physics},
  volume  = {22},
  number  = {42},
  pages   = {24270--24281},
  year    = {2020},
  doi     = {10.1039/d0cp04106h}
}

@article{magnusson2024tcqc,
  author  = {Magnusson, Erika and Fitzpatrick, Aaron and Knecht, Stefan and Rahm, Martin and Dobrautz, Werner},
  title   = {Towards efficient quantum computing for quantum chemistry: reducing circuit complexity with transcorrelated and adaptive ansatz techniques},
  journal = {Faraday Discussions},
  volume  = {254},
  pages   = {402--428},
  year    = {2024},
  doi     = {10.1039/d4fd00039k}
}

@misc{corbett2026tcqc,
  author        = {Corbett, Benjamin and Miyake, Akimasa},
  title         = {Explicitly correlated ground states with a feedback-free variational hybrid algorithm},
  year          = {2026},
  eprint        = {2610.18681},
  archivePrefix = {arXiv},
  primaryClass  = {quant-ph}
}

@article{davidson1975,
  author  = {Davidson, Ernest R.},
  title   = {The iterative calculation of a few of the lowest eigenvalues and corresponding eigenvectors of large real-symmetric matrices},
  journal = {Journal of Computational Physics},
  volume  = {17},
  number  = {1},
  pages   = {87--94},
  year    = {1975},
  doi     = {10.1016/0021-9991(75)90065-0}
}

@article{hirao1982,
  author  = {Hirao, K. and Nakatsuji, H.},
  title   = {A generalization of the {Davidson}'s method to large nonsymmetric eigenvalue problems},
  journal = {Journal of Computational Physics},
  volume  = {45},
  number  = {2},
  pages   = {246--254},
  year    = {1982},
  doi     = {10.1016/0021-9991(82)90119-x}
}

@article{wahlenstrothman2016,
  author  = {Wahlen-Strothman, J. M. and Scuseria, G. E.},
  title   = {Biorthogonal projected energies of a {Gutzwiller} similarity transformed {H}amiltonian},
  journal = {Journal of Physics: Condensed Matter},
  volume  = {28},
  number  = {48},
  pages   = {485502},
  year    = {2016},
  doi     = {10.1088/0953-8984/28/48/485502}
}

@article{neuscamman2011,
  author  = {Neuscamman, Eric and Changlani, Hitesh and Kinder, Jesse and Chan, Garnet Kin-Lic},
  title   = {Nonstochastic algorithms for {Jastrow}-{Slater} and correlator product state wave functions},
  journal = {Physical Review B},
  volume  = {84},
  number  = {20},
  pages   = {205132},
  year    = {2011},
  doi     = {10.1103/physrevb.84.205132}
}

@misc{javadiabhari2024qiskit,
  author        = {Javadi-Abhari, Ali and Treinish, Matthew and Krsulich, Kevin and Wood, Christopher J. and Lishman, Jake and Gacon, Julien and Martiel, Simon and Nation, Paul D. and Bishop, Lev S. and Cross, Andrew W. and Johnson, Blake R. and Gambetta, Jay M.},
  title         = {Quantum computing with {Qiskit}},
  year          = {2024},
  eprint        = {2405.08810},
  archivePrefix = {arXiv},
  primaryClass  = {quant-ph}
}

@misc{qiskitsqd2024,
  author       = {Saki, Abdullah Ash and Barison, Stefano and Fuller, Bryce and Garrison, James R. and Glick, Jennifer R. and Johnson, Caleb and Mezzacapo, Antonio and Robledo-Moreno, Javier and Rossmannek, Max and Schweigert, Paul and Sitdikov, Iskandar and Sung, Kevin J.},
  title        = {{Qiskit SQD}: sample-based quantum diagonalization},
  howpublished = {\url{https://github.com/Qiskit/qiskit-sqd}},
  year         = {2024}
}

@misc{leicester2026basis,
  author        = {Leicester, Adam and Wang, Zixu and Mandell, Jack and Xu, Yangyang and Raisuddin, Osama Muhammad and Zhang, Haimeng and Shi, Jian},
  title         = {A Basis-Aware Approach to Quantum Sampling of the {Fermi-Hubbard} Ladder},
  year          = {2026},
  eprint        = {2610.03654},
  archivePrefix = {arXiv},
  primaryClass  = {quant-ph}
}

@article{nakagawa2024adaptqsci,
  author        = {Nakagawa, Yuya O. and Kamoshita, Masahiko and Mizukami, Wataru and Sudo, Shotaro and Ohnishi, Yu-ya},
  title         = {{ADAPT-QSCI}: Adaptive Construction of an Input State for Quantum-Selected Configuration Interaction},
  journal       = {Journal of Chemical Theory and Computation},
  volume        = {20},
  number        = {24},
  pages         = {10817--10825},
  year          = {2024},
  doi           = {10.1021/acs.jctc.4c00846},
  eprint        = {2311.01105},
  archivePrefix = {arXiv},
  primaryClass  = {quant-ph}
}

@article{sugisaki2025hsbqsci,
  author        = {Sugisaki, Kenji and Kanno, Shu and Itoko, Toshinari and Sakuma, Rei and Yamamoto, Naoki},
  title         = {Hamiltonian simulation-based quantum-selected configuration interaction for large-scale electronic structure calculations with a quantum computer},
  journal       = {Physical Chemistry Chemical Physics},
  volume        = {27},
  number        = {38},
  pages         = {20869--20884},
  year          = {2025},
  doi           = {10.1039/D5CP02202A},
  eprint        = {2412.07218},
  archivePrefix = {arXiv},
  primaryClass  = {quant-ph}
}

@misc{yu2025skqd,
  author        = {Yu, Jeffery and {Robledo Moreno}, Javier and Iosue, Joseph T. and Bertels, Luke and Claudino, Daniel and Fuller, Bryce and Groszkowski, Peter and Humble, Travis S. and Jurcevic, Petar and Kirby, William and Maier, Thomas A. and Motta, Mario and Pokharel, Bibek and Seif, Alireza and Shehata, Amir and Sung, Kevin J. and Tran, Minh C. and Tripathi, Vinay and Mezzacapo, Antonio and Sharma, Kunal},
  title         = {Quantum-Centric Algorithm for Sample-Based {Krylov} Diagonalization},
  year          = {2025},
  eprint        = {2501.09702},
  archivePrefix = {arXiv},
  primaryClass  = {quant-ph}
}

@misc{piccinelli2025sqdrift,
  author        = {Piccinelli, Samuele and Baiardi, Alberto and Barison, Stefano and Rossmannek, Max and {Carrera Vazquez}, Almudena and Tacchino, Francesco and Mensa, Stefano and Altamura, Edoardo and Alavi, Ali and Motta, Mario and Robledo-Moreno, Javier and Kirby, William and Sharma, Kunal and Mezzacapo, Antonio and Tavernelli, Ivano},
  title         = {Quantum chemistry with provable convergence via randomized sample-based {Krylov} quantum diagonalization},
  year          = {2025},
  eprint        = {2508.02578},
  archivePrefix = {arXiv},
  primaryClass  = {quant-ph}
}

@article{barison2025extsqd,
  author        = {Barison, Stefano and {Robledo Moreno}, Javier and Motta, Mario},
  title         = {Quantum-centric computation of molecular excited states with extended sample-based quantum diagonalization},
  journal       = {Quantum Science and Technology},
  volume        = {10},
  number        = {2},
  pages         = {025034},
  year          = {2025},
  doi           = {10.1088/2058-9565/adb781},
  eprint        = {2411.00468},
  archivePrefix = {arXiv},
  primaryClass  = {quant-ph}
}

@article{kaliakin2025intermolecular,
  author        = {Kaliakin, Danil and Shajan, Akhil and Liang, Fangchun and {Robledo Moreno}, Javier and Li, Zhen and Mitra, Abhishek and Motta, Mario and Johnson, Caleb and Saki, Abdullah Ash and Das, Susanta and Sitdikov, Iskandar and Mezzacapo, Antonio and Merz, Jr., Kenneth M.},
  title         = {Accurate quantum-centric simulations of intermolecular interactions},
  journal       = {Communications Physics},
  volume        = {8},
  pages         = {396},
  year          = {2025},
  doi           = {10.1038/s42005-025-02305-9},
  eprint        = {2410.09209},
  archivePrefix = {arXiv},
  primaryClass  = {quant-ph}
}

@article{shirakawa2027closedloop,
  author        = {Shirakawa, Tomonori and Robledo-Moreno, Javier and Itoko, Toshinari and Tripathi, Vinay and Ueda, Kento and Kawashima, Yukio and Broers, Lukas and Kirby, William and Pathak, Himadri and Paik, Hanhee and Tsuji, Miwako and Kodama, Yuetsu and Sato, Mitsuhisa and Evangelinos, Constantinos and Seelam, Seetharami and Walkup, Robert and Yunoki, Seiji and Motta, Mario and Jurcevic, Petar and Horii, Hiroshi and Mezzacapo, Antonio},
  title         = {Closed-loop calculations of electronic structure on a quantum processor and a classical supercomputer at full scale},
  journal       = {Future Generation Computer Systems},
  volume        = {186},
  pages         = {108731},
  year          = {2027},
  doi           = {10.1016/j.future.2026.108731},
  eprint        = {2511.00224},
  archivePrefix = {arXiv},
  primaryClass  = {quant-ph}
}

@misc{merz2026crossing,
  author        = {Merz, Jr., Kenneth M. and Shajan, Akhil and Kaliakin, Danil and Liang, Fangchun and Otsuka, Yuichi and Shirakawa, Tomonori and Broers, Lukas and Xu, Han and Tsuji, Miwako and Sato, Mitsuhisa and Yunoki, Seiji and Wakizaka, Ryo and Kawashima, Yukio and Doi, Jun and Takahashi, Hitomi and Itoko, Toshinari and Horii, Hiroshi and Pellegrini, Thaddeus and {Robledo Moreno}, Javier and Sung, Kevin J. and Fejer, Ella and Walkup, Robert and Seelam, Seetharami and Motta, Mario},
  title         = {Crossing the 12,000-atom barrier with heterogeneous quantum-classical supercomputing: quantum chemistry of protein-ligand complexes},
  year          = {2026},
  eprint        = {2605.01138},
  archivePrefix = {arXiv},
  primaryClass  = {quant-ph}
}

@misc{akbar2026spinaware,
  author        = {Akbar, Muhammad Arsalan Ali and K{\"u}hne, Thomas D. and Kais, Sabre and Dobrautz, Werner},
  title         = {Machine-learned active spaces enable quantum calculations of spin-state energetics of transition-metal complexes on quantum hardware},
  year          = {2026},
  eprint        = {2611.19049},
  archivePrefix = {arXiv},
  primaryClass  = {quant-ph}
}

@misc{nogaki2026ferromagnetism,
  author        = {Nogaki, Kosuke and Shirakawa, Tomonori and Yunoki, Seiji and Arita, Ryotaro},
  title         = {Quantum-centric assessment of saturated ferromagnetism beyond the flat-band limit},
  year          = {2026},
  eprint        = {2611.34204},
  archivePrefix = {arXiv},
  primaryClass  = {cond-mat.str-el}
}

@misc{bruenning2026skqdhubbard,
  author        = {Bruenning, Matthew and Chakraborty, Amarnath and Laurell, Pontus},
  title         = {Benchmarking sample-based {Krylov} quantum diagonalization for {Hubbard} models on near-term superconducting quantum computers},
  year          = {2026},
  eprint        = {2612.00460},
  archivePrefix = {arXiv},
  primaryClass  = {cond-mat.str-el}
}

@article{ohgoe2025qsciband,
  author        = {Ohgoe, Takahiro and Iwakiri, Hokuto and Ichikawa, Kazuhide and Koh, Sho and Kohda, Masaya},
  title         = {Quantum Computation of a Quasiparticle Band Structure with the Quantum-Selected Configuration Interaction},
  journal       = {Journal of the Physical Society of Japan},
  volume        = {94},
  number        = {11},
  pages         = {114002},
  year          = {2025},
  doi           = {10.7566/JPSJ.94.114002},
  eprint        = {2504.00309},
  archivePrefix = {arXiv},
  primaryClass  = {quant-ph}
}

@article{duriez2026bandgaps,
  author        = {Duriez, Alan and Carvalho, Pamela C. and Barroca, Marco Antonio and Zipoli, Federico and Jaderberg, Ben and {Neumann Barros Ferreira}, Rodrigo and Sharma, Kunal and Mezzacapo, Antonio and Wunsch, Benjamin and Steiner, Mathias},
  title         = {Computing band gaps of periodic materials via sample-based quantum diagonalization},
  journal       = {npj Computational Materials},
  volume        = {12},
  pages         = {271},
  year          = {2026},
  doi           = {10.1038/s41524-026-02059-0},
  eprint        = {2503.10901},
  archivePrefix = {arXiv},
  primaryClass  = {quant-ph}
}

@misc{chongder2026pite,
  author        = {Chongder, Sumit Tapas},
  title         = {Probabilistic imaginary-time evolution as a sampler for sample-based quantum diagonalization: an equal-shot and gate-cost benchmark},
  year          = {2026},
  eprint        = {2612.12947},
  archivePrefix = {arXiv},
  primaryClass  = {quant-ph}
}

@misc{robledomoreno2023orbitalrotations,
  author        = {{Robledo Moreno}, Javier and Cohn, Jeffrey and Sels, Dries and Motta, Mario},
  title         = {Enhancing the Expressivity of Variational Neural, and Hardware-Efficient Quantum States Through Orbital Rotations},
  year          = {2023},
  eprint        = {2302.11588},
  archivePrefix = {arXiv},
  primaryClass  = {quant-ph}
}

@misc{okuno2026rotatedframe,
  author        = {Okuno, Yukihiro},
  title         = {Rotated-Frame Determinant Discovery for Ground- and Excited-State Quantum Selected Configuration Interaction},
  year          = {2026},
  eprint        = {2611.05941},
  archivePrefix = {arXiv},
  primaryClass  = {quant-ph}
}

@misc{stockinger2026sqdaa,
  author        = {Stockinger, Nina and N{\"u}tzel, Ludwig and Hartmann, Michael J.},
  title         = {Sample-Based Quantum Diagonalization with Amplitude Amplification},
  year          = {2026},
  eprint        = {2605.02565},
  archivePrefix = {arXiv},
  primaryClass  = {quant-ph}
}

@misc{brabec2026fixedbudget,
  author        = {Brabec, Ji{\v{r}}{\'\i} and Veis, Libor},
  title         = {Understanding the origins of fixed-budget energy gains in sample-based quantum chemistry},
  year          = {2026},
  eprint        = {2612.20207},
  archivePrefix = {arXiv},
  primaryClass  = {physics.chem-ph}
}

@misc{walkup2026gpu,
  author        = {Walkup, Robert and J{\"a}ykk{\"a}, Juha and Pasichnyk, Igor and Streeter, Zachary and {\'S}wirydowicz, Kasia and Tukiainen, Mikko and Eckert, Yasuko and Bertels, Luke and Claudino, Daniel and Groszkowski, Peter and Humble, Travis S. and Evangelinos, Constantinos and Robledo-Moreno, Javier and Kirby, William and Mezzacapo, Antonio and C{\'o}rcoles, Antonio and Seelam, Seetharami},
  title         = {Scaling Sample-Based Quantum Diagonalization on {GPU}-Accelerated Systems using {OpenMP} Offload},
  year          = {2026},
  eprint        = {2601.16169},
  archivePrefix = {arXiv},
  primaryClass  = {cs.ET}
}

@misc{golts2026eigensolvers,
  author        = {Golts, Alex and Shoshan, Yoel and Levine, Yishai and Hamri, May and Born, Jannis and Ruch, Patrick and Ratner, Vadim and Raboh, Moshiko and {Van Elst}, Anna and Zipoli, Federico and Cadow-Gossweiler, Joris and Kosugi, Akihiro and Schaller, Joris and Hexter, Efrat and Manica, Matteo},
  title         = {Eigensolvers for sample-based quantum diagonalization: a controlled benchmark},
  year          = {2026},
  eprint        = {2612.10528},
  archivePrefix = {arXiv},
  primaryClass  = {cs.MS}
}

@misc{xu2026filter,
  author        = {Xu, Han and Shirakawa, Tomonori and Yunoki, Seiji},
  title         = {Filter-assisted quantum subspace diagonalization via wavefunction sparsity engineering},
  year          = {2026},
  eprint        = {2605.28040},
  archivePrefix = {arXiv},
  primaryClass  = {quant-ph}
}

@article{hirschfelder1963poles,
  author  = {Hirschfelder, Joseph O.},
  title   = {Removal of Electron--Electron Poles from Many-Electron {H}amiltonians},
  journal = {The Journal of Chemical Physics},
  volume  = {39},
  number  = {11},
  pages   = {3145--3146},
  year    = {1963},
  doi     = {10.1063/1.1734157}
}

@article{tenno2000feasible,
  author  = {Ten-no, Seiichiro},
  title   = {A feasible transcorrelated method for treating electronic cusps using a frozen {G}aussian geminal},
  journal = {Chemical Physics Letters},
  volume  = {330},
  number  = {1--2},
  pages   = {169--174},
  year    = {2000},
  doi     = {10.1016/S0009-2614(00)01066-6}
}

@article{tsuneyuki2008solids,
  author  = {Tsuneyuki, Shinji},
  title   = {Transcorrelated Method: Another Possible Way towards Electronic Structure Calculation of Solids},
  journal = {Progress of Theoretical Physics Supplement},
  volume  = {176},
  pages   = {134--142},
  year    = {2008},
  doi     = {10.1143/PTPS.176.134}
}

@article{ammar2022tcsci,
  author        = {Ammar, Abdallah and Scemama, Anthony and Giner, Emmanuel},
  title         = {Extension of selected configuration interaction for transcorrelated methods},
  journal       = {The Journal of Chemical Physics},
  volume        = {157},
  number        = {13},
  pages         = {134107},
  year          = {2022},
  doi           = {10.1063/5.0115524},
  eprint        = {2207.08399},
  archivePrefix = {arXiv}
}

@article{kumar2022tcqc,
  author        = {Kumar, Ashutosh and Asthana, Ayush and Masteran, Conner and Valeev, Edward F. and Zhang, Yu and Cincio, Lukasz and Tretiak, Sergei and Dub, Pavel A.},
  title         = {Quantum Simulation of Molecular Electronic States with a Transcorrelated {H}amiltonian: Higher Accuracy with Fewer Qubits},
  journal       = {Journal of Chemical Theory and Computation},
  volume        = {18},
  number        = {9},
  pages         = {5312--5324},
  year          = {2022},
  doi           = {10.1021/acs.jctc.2c00520},
  eprint        = {2201.09852},
  archivePrefix = {arXiv}
}

@article{paldus1984polyene,
  author  = {Paldus, J. and Takahashi, M. and Cho, R. W. H.},
  title   = {Coupled-cluster approach to electron correlation in one dimension: Cyclic polyene model in delocalized basis},
  journal = {Physical Review B},
  volume  = {30},
  number  = {8},
  pages   = {4267--4291},
  year    = {1984},
  doi     = {10.1103/PhysRevB.30.4267}
}

@article{piecuch1990polyene,
  author  = {Piecuch, Piotr and Zarrabian, Sohrab and Paldus, Josef and {\v{C}}{\'\i}{\v{z}}ek, Ji{\v{r}}{\'\i}},
  title   = {Coupled-cluster approaches with an approximate account of triexcitations and the optimized-inner-projection technique. {II}. {C}oupled-cluster results for cyclic-polyene model systems},
  journal = {Physical Review B},
  volume  = {42},
  number  = {6},
  pages   = {3351--3379},
  year    = {1990},
  doi     = {10.1103/PhysRevB.42.3351}
}

@article{bulik2015ccd0,
  author        = {Bulik, Ireneusz W. and Henderson, Thomas M. and Scuseria, Gustavo E.},
  title         = {Can Single-Reference Coupled Cluster Theory Describe Static Correlation?},
  journal       = {Journal of Chemical Theory and Computation},
  volume        = {11},
  number        = {7},
  pages         = {3171--3179},
  year          = {2015},
  doi           = {10.1021/acs.jctc.5b00422},
  eprint        = {1505.01894},
  archivePrefix = {arXiv}
}

@article{jeszenszki2020ultracold,
  author        = {Jeszenszki, P{\'e}ter and Ebling, Ulrich and Luo, Hongjun and Alavi, Ali and Brand, Joachim},
  title         = {Eliminating the wave-function singularity for ultracold atoms by a similarity transformation},
  journal       = {Physical Review Research},
  volume        = {2},
  number        = {4},
  pages         = {043270},
  year          = {2020},
  doi           = {10.1103/PhysRevResearch.2.043270},
  eprint        = {2002.05987},
  archivePrefix = {arXiv}
}

@article{haupt2023jastrow,
  author        = {Haupt, J. Philip and Hosseini, Seyed Mohammadreza and L{\'o}pez R{\'\i}os, Pablo and Dobrautz, Werner and Cohen, Aron and Alavi, Ali},
  title         = {Optimizing {J}astrow factors for the transcorrelated method},
  journal       = {The Journal of Chemical Physics},
  volume        = {158},
  number        = {22},
  pages         = {224105},
  year          = {2023},
  doi           = {10.1063/5.0147877},
  eprint        = {2302.13683},
  archivePrefix = {arXiv}
}

@article{booth2009fciqmc,
  author  = {Booth, George H. and Thom, Alex J. W. and Alavi, Ali},
  title   = {Fermion {Monte Carlo} without fixed nodes: {A} game of life, death, and annihilation in {Slater} determinant space},
  journal = {The Journal of Chemical Physics},
  volume  = {131},
  number  = {5},
  pages   = {054106},
  year    = {2009},
  doi     = {10.1063/1.3193710}
}

@article{guther2021be2,
  author  = {Guther, Kai and Cohen, Aron J. and Luo, Hongjun and Alavi, Ali},
  title   = {Binding curve of the beryllium dimer using similarity-transformed {FCIQMC}: {S}pectroscopic accuracy with triple-zeta basis sets},
  journal = {The Journal of Chemical Physics},
  volume  = {155},
  number  = {1},
  pages   = {011102},
  year    = {2021},
  doi     = {10.1063/5.0055575}
}

@article{dobrautz2022onepar,
  author  = {Dobrautz, Werner and Cohen, Aron J. and Alavi, Ali and Giner, Emmanuel},
  title   = {Performance of a one-parameter correlation factor for transcorrelation: {S}tudy on a series of second row atomic and molecular systems},
  journal = {The Journal of Chemical Physics},
  volume  = {156},
  number  = {23},
  pages   = {234108},
  year    = {2022},
  doi     = {10.1063/5.0088981}
}

@article{thouless1960,
  author  = {Thouless, D. J.},
  title   = {Stability conditions and nuclear rotations in the {Hartree-Fock} theory},
  journal = {Nuclear Physics},
  volume  = {21},
  pages   = {225--232},
  year    = {1960},
  doi     = {10.1016/0029-5582(60)90048-1}
}

@article{clements2016,
  author  = {Clements, William R. and Humphreys, Peter C. and Metcalf, Benjamin J. and Kolthammer, W. Steven and Walmsley, Ian A.},
  title   = {Optimal design for universal multiport interferometers},
  journal = {Optica},
  volume  = {3},
  number  = {12},
  pages   = {1460},
  year    = {2016},
  doi     = {10.1364/optica.3.001460}
}

@article{motta2021lowrank,
  author  = {Motta, Mario and Ye, Erika and McClean, Jarrod R. and Li, Zhendong and Minnich, Austin J. and Babbush, Ryan and Chan, Garnet Kin-Lic},
  title   = {Low rank representations for quantum simulation of electronic structure},
  journal = {npj Quantum Information},
  volume  = {7},
  number  = {1},
  pages   = {83},
  year    = {2021},
  doi     = {10.1038/s41534-021-00416-z}
}

@article{matsuzawa2020jastrow,
  author  = {Matsuzawa, Yuta and Kurashige, Yuki},
  title   = {{Jastrow}-type Decomposition in Quantum Chemistry for Low-Depth Quantum Circuits},
  journal = {Journal of Chemical Theory and Computation},
  volume  = {16},
  number  = {2},
  pages   = {944--952},
  year    = {2020},
  doi     = {10.1021/acs.jctc.9b00963}
}

@article{sung2026ffsim,
  author  = {Sung, Kevin J. and Choi, Inho and Amico, Mirko and Andrews, Bartholomew and Ayantuna, Esra and Belagali, Hrishikesh and Kawashima, Yukio and LaRose, Ryan and Lin, Wan-Hsuan and Omanovic, David and Piccinelli, Samuele and Robledo Moreno, Javier and Saki, Abdullah Ash and Shee, James and Shin, Soyoung and Tasbolatov, Sabyrzhan and Tran, Minh C. and Ueda, Kento and Zhang, Haimeng and Motta, Mario},
  title   = {ffsim: faster simulation of fermionic quantum circuits},
  journal = {Quantum},
  volume  = {10},
  pages   = {2287},
  year    = {2026},
  doi     = {10.22331/q-2026-11-27-2287}
}

@article{lieb1968hubbard1d,
  author  = {Lieb, Elliott H. and Wu, F. Y.},
  title   = {Absence of {Mott} Transition in an Exact Solution of the Short-Range, One-Band Model in One Dimension},
  journal = {Physical Review Letters},
  volume  = {20},
  number  = {25},
  pages   = {1445--1448},
  year    = {1968},
  doi     = {10.1103/physrevlett.20.1445}
}

@article{kats2013dcd,
  author  = {Kats, Daniel and Manby, Frederick R.},
  title   = {Communication: The distinguishable cluster approximation},
  journal = {The Journal of Chemical Physics},
  volume  = {139},
  number  = {2},
  pages   = {021102},
  year    = {2013},
  doi     = {10.1063/1.4813481}
}

@article{guther2020neci,
  author  = {Guther, Kai and Anderson, Robert J. and Blunt, Nick S. and Bogdanov, Nikolay A. and Cleland, Deidre and Dattani, Nike and Dobrautz, Werner and Ghanem, Khaldoon and Jeszenszki, P{\'e}ter and Liebermann, Niklas and Li Manni, Giovanni and Lozovoi, Alexander Y. and Luo, Hongjun and Ma, Dongxia and Merz, Florian and Overy, Catherine and Rampp, Markus and Samanta, Pradipta Kumar and Schwarz, Lauretta R. and Shepherd, James J. and Smart, Simon D. and Vitale, Eugenio and Weser, Oskar and Booth, George H. and Alavi, Ali},
  title   = {{NECI}: {N}-{E}lectron {C}onfiguration {I}nteraction with an emphasis on state-of-the-art stochastic methods},
  journal = {The Journal of Chemical Physics},
  volume  = {153},
  number  = {3},
  pages   = {034107},
  year    = {2020},
  doi     = {10.1063/5.0005754}
}

@article{lin2026lucjinit,
  author  = {Lin, Wan-Hsuan and Liang, Fangchun and Motta, Mario and Zhang, Haimeng and Merz, Jr., Kenneth M. and Sung, Kevin J.},
  title   = {Improved parameter initialization for the (local) unitary cluster {Jastrow} ansatz},
  journal = {Quantum},
  volume  = {10},
  pages   = {2278},
  year    = {2026},
  doi     = {10.22331/q-2026-11-19-2278}
}

@misc{gaberle2026sqdhubbard,
  author        = {Gaberle, Cedric and Jattana, Manpreet Singh},
  title         = {A Critical Assessment of the Sample-Based Quantum Diagonalization for {Heisenberg} and {Hubbard} Models},
  year          = {2026},
  eprint        = {2605.02494},
  archivePrefix = {arXiv},
  primaryClass  = {quant-ph}
}

@misc{vanrossum2026sampling,
  author        = {van Rossum, Connor and Cohn, Jeffery and Shrapnel, Sally and Gupta, Riddhi},
  title         = {Improved quantum sampling methods for molecular simulations},
  year          = {2026},
  eprint        = {2608.11569},
  archivePrefix = {arXiv},
  primaryClass  = {quant-ph}
}

@article{schraivogel2023tccc2,
  author  = {Schraivogel, Thomas and Christlmaier, Evelin Martine Corvid and L{\'o}pez R{\'i}os, Pablo and Alavi, Ali and Kats, Daniel},
  title   = {Transcorrelated coupled cluster methods. {II}. {M}olecular systems},
  journal = {The Journal of Chemical Physics},
  volume  = {158},
  number  = {21},
  pages   = {214106},
  year    = {2023},
  doi     = {10.1063/5.0151412}
}

@article{cohen2019tc,
  author  = {Cohen, Aron J. and Luo, Hongjun and Guther, Kai and Dobrautz, Werner and Tew, David P. and Alavi, Ali},
  title   = {Similarity transformation of the electronic {Schr{\"o}dinger} equation via {Jastrow} factorization},
  journal = {The Journal of Chemical Physics},
  volume  = {151},
  number  = {6},
  pages   = {061101},
  year    = {2019},
  doi     = {10.1063/1.5116024}
}

@article{luo2018tcfciqmc,
  author  = {Luo, Hongjun and Alavi, Ali},
  title   = {Combining the Transcorrelated Method with Full Configuration Interaction Quantum {Monte} {Carlo}: Application to the Homogeneous Electron Gas},
  journal = {Journal of Chemical Theory and Computation},
  volume  = {14},
  number  = {3},
  pages   = {1403--1411},
  year    = {2018},
  doi     = {10.1021/acs.jctc.7b01257}
}

@misc{hong2026tcconditioning,
  author        = {Hong, Cheng-Lin and Koridon, Emiel and Faehrmann, Paul K. and K{\"u}hne, Thomas D. and Polla, Stefano and Dobrautz, Werner},
  title         = {From Wavefunction Regularity to Eigenvector Conditioning: Accuracy--Cost Trade-offs of Quantum Algorithms for Non-{H}ermitian Transcorrelated {H}amiltonians},
  year          = {2026},
  eprint        = {2609.39452},
  archivePrefix = {arXiv},
  primaryClass  = {quant-ph}
}

@misc{tcsqdlib,
  author    = {Dobrautz, Werner},
  title     = {{tcsqd}: a {Fortran} library for projected transcorrelated {Hubbard} {Hamiltonians}, version 1.0.0},
  year      = {2026},
  publisher = {Zenodo},
  note      = {{Zenodo}, doi:10.5281/zenodo.25506849},
  doi       = {10.5281/zenodo.25506849},
  url       = {https://github.com/AI-4-Quantum/tcsqd}
}

@misc{tcsqddata,
  author    = {Dobrautz, Werner},
  title     = {Data and scripts for ``{Sample-Based} {Quantum} {Diagonalization} of {Similarity-Transformed} {Hamiltonians} for {Strongly} {Correlated} {Systems}'', version 1.0.0},
  year      = {2026},
  publisher = {Zenodo},
  note      = {{Zenodo}, doi:10.5281/zenodo.25506859},
  doi       = {10.5281/zenodo.25506859},
  url       = {https://github.com/AI-4-Quantum/tc-sqd-data}
}

@misc{liao2026isdf,
  author        = {Liao, Ke and Cheng, Yifan and Dobrautz, Werner and Zhu, Tianyu and Alavi, Ali},
  title         = {Interpolative Separable Density-Fitting for Transcorrelated {Hamiltonians}},
  year          = {2026},
  eprint        = {2607.17314},
  archivePrefix = {arXiv},
  primaryClass  = {physics.chem-ph}
}

@article{bauer2024noctua2,
  author  = {Bauer, Carsten and Kenter, Tobias and Lass, Michael and Mazur, Lukas and Meyer, Marius and Nitsche, Holger and Riebler, Heinrich and Schade, Robert and Schwarz, Michael and Winnwa, Nils and Wiens, Alex and Wu, Xin and Plessl, Christian and Simon, Jens},
  title   = {{Noctua 2} Supercomputer},
  journal = {Journal of large-scale research facilities JLSRF},
  volume  = {9},
  number  = {1},
  pages   = {A187},
  year    = {2024},
  doi     = {10.17815/jlsrf-8-187}
}

@misc{ehtesabi2025otus,
  author        = {Ehtesabi, Sadaf and Hossain, Manoar and Kenter, Tobias and Krawinkel, Andreas and Nitsche, Holger and Ostermann, Lukas and Plessl, Christian and Riebler, Heinrich and Rohde, Stefan and Schade, Robert and Schwarz, Michael and Simon, Jens and Winnwa, Nils and Wiens, Alex and Wu, Xin},
  title         = {{Otus} Supercomputer},
  year          = {2025},
  eprint        = {2512.07401},
  archivePrefix = {arXiv},
  primaryClass  = {cs.DC}
}

@article{leblanc2015hubbard,
  author        = {LeBlanc, J. P. F. and Antipov, Andrey E. and Becca, Federico and Bulik, Ireneusz W. and Chan, Garnet Kin-Lic and Chung, Chia-Min and Deng, Youjin and Ferrero, Michel and Henderson, Thomas M. and Jim{\'e}nez-Hoyos, Carlos A. and Kozik, E. and Liu, Xuan-Wen and Millis, Andrew J. and Prokof'ev, N. V. and Qin, Mingpu and Scuseria, Gustavo E. and Shi, Hao and Svistunov, B. V. and Tocchio, Luca F. and Tupitsyn, I. S. and White, Steven R. and Zhang, Shiwei and Zheng, Bo-Xiao and Zhu, Zhenyue and Gull, Emanuel},
  collaboration = {{Simons Collaboration on the Many-Electron Problem}},
  title         = {Solutions of the Two-Dimensional {Hubbard} Model: Benchmarks and Results from a Wide Range of Numerical Algorithms},
  journal       = {Physical Review X},
  volume        = {5},
  number        = {4},
  pages         = {041041},
  year          = {2015},
  doi           = {10.1103/PhysRevX.5.041041}
}

@article{qin2022hubbard,
  author  = {Qin, Mingpu and Sch{\"a}fer, Thomas and Andergassen, Sabine and Corboz, Philippe and Gull, Emanuel},
  title   = {The {Hubbard} Model: A Computational Perspective},
  journal = {Annual Review of Condensed Matter Physics},
  volume  = {13},
  pages   = {275--302},
  year    = {2022},
  doi     = {10.1146/annurev-conmatphys-090921-033948}
}

@article{yeteraydeniz2026rydberg,
  author        = {Yeter-Aydeniz, K{\"u}bra and Bauer, Nora M.},
  title         = {Towards studying superconductivity in the {Fermi-Hubbard} model on {Rydberg} atoms},
  journal       = {Quantum Science and Technology},
  volume        = {11},
  number        = {4},
  pages         = {0450a8},
  year          = {2026},
  doi           = {10.1088/2058-9565/aeb3a7},
  eprint        = {2603.06529},
  archivePrefix = {arXiv}
}

@article{kats2014dcsd,
  author  = {Kats, Daniel},
  title   = {Communication: The distinguishable cluster approximation. {II}. {T}he role of orbital relaxation},
  journal = {The Journal of Chemical Physics},
  volume  = {141},
  number  = {6},
  pages   = {061101},
  year    = {2014},
  doi     = {10.1063/1.4892792}
}

@article{uvarov2026qeve,
  author        = {Uvarov, Alexey and Izmaylov, Artur F.},
  title         = {Accuracy and Resource Advantages of Quantum Eigenvalue Estimation with Non-{H}ermitian Transcorrelated Electronic {H}amiltonians},
  journal       = {Journal of Chemical Theory and Computation},
  volume        = {22},
  number        = {13},
  pages         = {6431--6443},
  year          = {2026},
  doi           = {10.1021/acs.jctc.6c00274},
  eprint        = {2511.21867},
  archivePrefix = {arXiv}
}

@article{feniou2026realspace,
  author        = {Feniou, C{\'e}sar and Cherfan, Christopher and Zylberman, Julien and Claudon, Baptiste and Piquemal, Jean-Philip and Giner, Emmanuel},
  title         = {Real-space chemistry on quantum computers: a fault-tolerant algorithm with adaptive grids and a transcorrelated extension},
  journal       = {Digital Discovery},
  volume        = {5},
  number        = {11},
  pages         = {5097--5116},
  year          = {2026},
  doi           = {10.1039/D6DD00002A},
  eprint        = {2507.20583},
  archivePrefix = {arXiv}
}

@article{sriluckshmy2026ghostgutzwiller,
  author        = {Sriluckshmy, P. V. and Jamet, Fran{\c{c}}ois and {\v{S}}imkovic, IV, Fedor},
  title         = {Quantum assisted ghost {Gutzwiller} ansatz},
  journal       = {Physical Review Research},
  year          = {2026},
  doi           = {10.1103/bk4j-kfkq},
  eprint        = {2506.21431},
  archivePrefix = {arXiv}
}

@article{paldus1974uga,
  author  = {Paldus, Josef},
  title   = {Group theoretical approach to the configuration interaction and perturbation theory calculations for atomic and molecular systems},
  journal = {The Journal of Chemical Physics},
  volume  = {61},
  number  = {12},
  pages   = {5321--5330},
  year    = {1974},
  doi     = {10.1063/1.1681883}
}

@article{shavitt1977guga,
  author  = {Shavitt, Isaiah},
  title   = {Graph theoretical concepts for the unitary group approach to the many-electron correlation problem},
  journal = {International Journal of Quantum Chemistry},
  volume  = {12},
  number  = {S11},
  pages   = {131--148},
  year    = {1977},
  doi     = {10.1002/qua.560120819}
}

@article{limanni2020compression,
  author  = {{Li Manni}, Giovanni and Dobrautz, Werner and Alavi, Ali},
  title   = {Compression of spin-adapted multiconfigurational wave functions in exchange-coupled polynuclear spin systems},
  journal = {Journal of Chemical Theory and Computation},
  volume  = {16},
  number  = {4},
  pages   = {2202--2215},
  year    = {2020},
  doi     = {10.1021/acs.jctc.9b01013}
}

@article{dobrautz2022heisenberg,
  author  = {Dobrautz, Werner and Katukuri, Vamshi M. and Bogdanov, Nikolay A. and Kats, Daniel and {Li Manni}, Giovanni and Alavi, Ali},
  title   = {Combined unitary and symmetric group approach applied to low-dimensional {Heisenberg} spin systems},
  journal = {Physical Review B},
  volume  = {105},
  number  = {19},
  pages   = {195123},
  year    = {2022},
  doi     = {10.1103/PhysRevB.105.195123}
}

@article{gandon2025spinadapted,
  author  = {Gandon, Anthony and Baiardi, Alberto and Rossmannek, Max and Dobrautz, Werner and Tavernelli, Ivano},
  title   = {Quantum computing in spin-adapted representations for efficient simulations of spin systems},
  journal = {PRX Quantum},
  volume  = {6},
  number  = {3},
  pages   = {030306},
  year    = {2025},
  doi     = {10.1103/dbnd-sl4j}
}

@misc{barison2026spinsqd,
  author        = {Barison, Stefano and Piccinelli, Samuele and Baiardi, Alberto and Tacchino, Francesco and Tavernelli, Ivano},
  title         = {Spin-adapted sample-based quantum diagonalization with randomized time evolution},
  year          = {2026},
  eprint        = {2611.18071},
  archivePrefix = {arXiv},
  primaryClass  = {quant-ph}
}

@article{dobrautz2021stochcasscf,
  author  = {Dobrautz, Werner and Weser, Oskar and Bogdanov, Nikolay A. and Alavi, Ali and {Li Manni}, Giovanni},
  title   = {Spin-pure stochastic-{CASSCF} via {GUGA-FCIQMC} applied to iron--sulfur clusters},
  journal = {Journal of Chemical Theory and Computation},
  volume  = {17},
  number  = {9},
  pages   = {5684--5703},
  year    = {2021},
  doi     = {10.1021/acs.jctc.1c00589}
}

@article{limanni2021fe4s4,
  author  = {{Li Manni}, Giovanni and Dobrautz, Werner and Bogdanov, Nikolay A. and Guther, Kai and Alavi, Ali},
  title   = {Resolution of low-energy states in spin-exchange transition-metal clusters: Case study of singlet states in [{Fe(III)}$_4${S}$_4$] cubanes},
  journal = {The Journal of Physical Chemistry A},
  volume  = {125},
  number  = {22},
  pages   = {4727--4740},
  year    = {2021},
  doi     = {10.1021/acs.jpca.1c00397}
}

@unpublished{brunander2026saqsci,
  author = {Brunander, Hampus and Ricci, Emanuele and Dobrautz, Werner},
  title  = {Spin-adapted quantum-selected configuration interaction in complete active space self-consistent field calculations},
  note   = {Submitted; data: doi:10.5281/zenodo.25480908},
  year   = {2026}
}
\fi

\end{document}